\PassOptionsToPackage{unicode}{hyperref}
\PassOptionsToPackage{hyphens}{url}
\PassOptionsToPackage{dvipsnames,svgnames,x11names}{xcolor}
\documentclass[
  11pt,
  a4paper,
]{article}
\usepackage{xcolor}
\usepackage[margin=3cm]{geometry}
\usepackage{amsmath,amssymb}
\usepackage{iftex}
\ifPDFTeX
  \usepackage[T1]{fontenc}
  \usepackage[utf8]{inputenc}
  \usepackage{textcomp} 
\else 
  \usepackage{unicode-math} 
  \defaultfontfeatures{Scale=MatchLowercase}
  \defaultfontfeatures[\rmfamily]{Ligatures=TeX,Scale=1}
\fi
\usepackage{lmodern}
\ifPDFTeX\else
\fi
\IfFileExists{upquote.sty}{\usepackage{upquote}}{}
\IfFileExists{microtype.sty}{
  \usepackage[]{microtype}
  \UseMicrotypeSet[protrusion]{basicmath} 
}{}
\usepackage{setspace}
\makeatletter
\@ifundefined{KOMAClassName}{
  \IfFileExists{parskip.sty}{%
    \usepackage{parskip}
  }{
    \setlength{\parindent}{0pt}
    \setlength{\parskip}{6pt plus 2pt minus 1pt}}
}{
  \KOMAoptions{parskip=half}}
\makeatother
\makeatletter
\ifx\paragraph\undefined\else
  \let\oldparagraph\paragraph
  \renewcommand{\paragraph}{
    \@ifstar
      \xxxParagraphStar
      \xxxParagraphNoStar
  }
  \newcommand{\xxxParagraphStar}[1]{\oldparagraph*{#1}\mbox{}}
  \newcommand{\xxxParagraphNoStar}[1]{\oldparagraph{#1}\mbox{}}
\fi
\ifx\subparagraph\undefined\else
  \let\oldsubparagraph\subparagraph
  \renewcommand{\subparagraph}{
    \@ifstar
      \xxxSubParagraphStar
      \xxxSubParagraphNoStar
  }
  \newcommand{\xxxSubParagraphStar}[1]{\oldsubparagraph*{#1}\mbox{}}
  \newcommand{\xxxSubParagraphNoStar}[1]{\oldsubparagraph{#1}\mbox{}}
\fi
\makeatother

\usepackage{longtable,booktabs,array}
\usepackage{calc} 
\usepackage{etoolbox}
\makeatletter
\patchcmd\longtable{\par}{\if@noskipsec\mbox{}\fi\par}{}{}
\makeatother
\IfFileExists{footnotehyper.sty}{\usepackage{footnotehyper}}{\usepackage{footnote}}
\makesavenoteenv{longtable}
\usepackage{graphicx}
\makeatletter
\newsavebox\pandoc@box
\newcommand*\pandocbounded[1]{
  \sbox\pandoc@box{#1}%
  \Gscale@div\@tempa{\textheight}{\dimexpr\ht\pandoc@box+\dp\pandoc@box\relax}%
  \Gscale@div\@tempb{\linewidth}{\wd\pandoc@box}%
  \ifdim\@tempb\p@<\@tempa\p@\let\@tempa\@tempb\fi
  \ifdim\@tempa\p@<\p@\scalebox{\@tempa}{\usebox\pandoc@box}%
  \else\usebox{\pandoc@box}%
  \fi%
}
\def\fps@figure{htbp}
\makeatother

\NewDocumentCommand\citeproctext{}{}

\makeatletter
 \let\@cite@ofmt\@firstofone
 \def\@biblabel#1{}
 \def\@cite#1#2{{#1\if@tempswa , #2\fi}}
\makeatother
\newlength{\cslhangindent}
\newlength{\csllabelwidth}
\newenvironment{CSLReferences}[2] 
 {\begin{list}{}{%
  \setlength{\itemindent}{0pt}
  \setlength{\leftmargin}{0pt}
  \setlength{\parsep}{0pt}
  \ifodd #1
   \setlength{\leftmargin}{\cslhangindent}
   \setlength{\itemindent}{-1\cslhangindent}
  \fi
  \setlength{\itemsep}{#2\baselineskip}}}
 {\end{list}}
\usepackage{calc}

\usepackage{etoolbox}
\ifPDFTeX\DeclareUnicodeCharacter{2212}{\ensuremath{-}}\fi
\usepackage{float}
\usepackage{caption}
\AtBeginEnvironment{table}{\singlespacing}
\AtBeginEnvironment{longtable}{\singlespacing\small}
\makeatletter
\@ifpackageloaded{caption}{}{\usepackage{caption}}
\AtBeginDocument{%
\ifdefined\contentsname
  \renewcommand*\contentsname{Table of contents}
\else
  \newcommand\contentsname{Table of contents}
\fi
\ifdefined\listfigurename
  \renewcommand*\listfigurename{List of Figures}
\else
  \newcommand\listfigurename{List of Figures}
\fi
\ifdefined\listtablename
  \renewcommand*\listtablename{List of Tables}
\else
  \newcommand\listtablename{List of Tables}
\fi
\ifdefined\figurename
  \renewcommand*\figurename{Figure}
\else
  \newcommand\figurename{Figure}
\fi
\ifdefined\tablename
  \renewcommand*\tablename{Table}
\else
  \newcommand\tablename{Table}
\fi
}
\@ifpackageloaded{float}{}{\usepackage{float}}
\floatstyle{ruled}
\@ifundefined{c@chapter}{\newfloat{codelisting}{h}{lop}}{\newfloat{codelisting}{h}{lop}[chapter]}
\floatname{codelisting}{Listing}

\usepackage{amsthm}
\theoremstyle{plain}
\newtheorem{proposition}{Proposition}[section]
\theoremstyle{remark}
\AtBeginDocument{}

\makeatother
\makeatletter
\@ifpackageloaded{caption}{}{\usepackage{caption}}
\@ifpackageloaded{subcaption}{}{\usepackage{subcaption}}
\makeatother
\usepackage{bookmark}
\IfFileExists{xurl.sty}{\usepackage{xurl}}{} 
\makeatletter
\@ifundefined{xmpquote}{}{}
\makeatother
\hypersetup{
  pdftitle={The Construction Premium},
  pdfauthor={Christoph Scheuch and Stefan Voigt},
  colorlinks=true,
  linkcolor={blue},
  filecolor={Maroon},
  citecolor={Blue},
  urlcolor={Blue},
  pdfcreator={LaTeX via pandoc}}

\title{The Construction Premium}
\author{Christoph Scheuch and Stefan Voigt\thanks{
  Christoph Scheuch is at Humboldt University of Berlin.
  Stefan Voigt is at University of Copenhagen and the Danish Finance Institute, e-mail: \href{mailto:stefan.voigt@econ.ku.dk}{stefan.voigt@econ.ku.dk}.
  Stefan Voigt gratefully acknowledges financial support from the Danish Finance Institute (DFI).
  We thank Lasse Heje Pedersen for helpful comments and suggestions.
}}
\date{December 2026}
\begin{document}
\maketitle

\setstretch{1.5}
\begin{abstract}

\noindent Factors that sort on the same characteristic earn different
alphas, depending on how they are constructed. Across 23,040
specifications of each of 170 characteristics, a Bayesian hierarchical
model separates the alpha of a characteristic from the construction
premium of each choice. Out of sample, the factors with the largest
construction premium earn a CAPM alpha 3.5\% per year higher than those
with the smallest, with a Sharpe ratio of 1.56. The factors earn this
construction premium in microcaps and through frequent trades. Trading
costs absorb the premium from microcaps, and the premium from frequent
trades when the characteristic changes fast.

\medskip\medskip



\end{abstract}
\newpage

\section{Introduction}\label{sec-introduction}

What premium do investors demand for exposure to value, or to momentum?
The standard answer is the premium of a factor that buys assets with a
high value of the characteristic and sells assets with a low value. Such
a factor is only one of many ways to turn the characteristic into a
tradable portfolio. Every portfolio sort requires construction choices,
such as the sample, the breakpoints, the weights, and the timing. We
call a combination of construction choices a \emph{specification}, and
the return of a portfolio sort on a characteristic with one
specification a \emph{factor}. Estimated factor premia differ widely
with the construction choices ({Menkveld et al.} 2024; Soebhag et al.
2024; Walter et al. 2024; Coqueret and Pérignon 2025; Goudarzi and
Ringgenberg 2026): across the specifications of one characteristic in
our data, plain OLS estimates of alpha, without any correction for
estimation error or multiple testing, have a median standard deviation
of 1.4\% per year.

A specification changes the premium of a factor when the specification
shifts weight toward assets whose returns covary differently with the
stochastic discount factor. If a stochastic discount factor prices all
assets, the expected excess return of an asset is its beta on the
tangency portfolio times the premium of that portfolio. A characteristic
predicts returns because the characteristic tells us something about
this beta. A portfolio sort estimates how expected returns vary with the
characteristic, without assuming the shape of this relation: the sort
ranks the assets by the characteristic and buys the top and sells the
bottom. A factor thus earns the premium of the characteristic, which
pays for the part of the beta that the current characteristic predicts,
plus a premium for how the factor is constructed, which we call the
\emph{construction premium}. The construction premium pays for the
difference that the weights of the portfolio make: the weights can
covary with the part of the expected returns that the characteristic
does \emph{not} span, and the weights can miss part of the premium of
the characteristic.

We show that the differences across the factors of a characteristic are
not just noise but contain a systematic construction premium. We
separate the alpha of a characteristic from the construction premium of
the choices that construct its factors. We construct the factors of 170
characteristics with every specification on a menu of 11 construction
decisions. A specification takes one choice at every decision, and the
23,040 specifications per characteristic give 3,916,800 factors.
Following Jensen et al. (2023), henceforth JKP, we estimate a Bayesian
hierarchical model of alphas. In JKP, factors of the same theme share
part of their alpha. We add a second link: factors of different
characteristics on the same specification share part of their
construction premium. The model splits the construction premium of each
choice, such as equal weights, into a \emph{common construction
premium}, the part that all characteristics share, and a
characteristic-specific construction premium. Construction choices
matter about as much as the characteristic itself. For 64\% of the
characteristics, the gap in alpha between the factors on the best and on
the worst specification exceeds the posterior characteristic alpha in
size, regardless of whether that alpha is positive or negative. Across
all characteristics, the common construction premium alone separates the
CAPM alphas of the factors on the best and on the worst specification by
2.1\% per year. The lag of the characteristic and the rebalancing
frequency, which together decide how up to date the characteristic is,
account for 0.7\% per year of this gap. The choices that decide which
assets the factor holds and with what weight, such as the weighting
scheme and the size filter, account for 1.4\% per year.

Construction choices move the alphas of most characteristics in the same
direction, because many choices, such as equal weights or a size filter,
shift weight in the same way for every characteristic. Consider the
weighting scheme. Compared with the average over all weighting schemes,
equal weights raise the alpha of 87\% of the characteristics, by 0.19\%
per year on average. Keeping the stocks below the 20th NYSE size
percentile in the sample raises alpha by 0.42\% per year relative to
dropping these stocks. Because most characteristics share the
construction premium of these choices, the construction premium is not
noise. Every factor carries the construction premium of its choices, and
so does every test that uses the factor.

In our model, most of the dispersion across the factors of a
characteristic is estimation error. The \emph{characteristic alpha} is
the part of the alpha that all factors of the characteristic share. Our
model implies that, without estimation error, the alphas of the factors
of the median characteristic would deviate from the characteristic alpha
with a standard deviation of only 0.61\% per year, against 1.37\% for
the estimated alphas. The variance of the alphas is thus
\((0.61/1.37)^2\), or about 20\%, of the variance of the estimated
alphas, and estimation error accounts for the other 80\%. The reference
factors, the factors on the specifications closest to the original
studies according to Chen and Zimmermann (2022), have estimated alphas
of 5.8\% per year on average, against posterior alphas of 2.9\% per
year. Our model thus attributes 49\% of the estimated alpha of the
reference factors to estimation error.

The posterior pulls the estimated alphas toward zero, the more so the
noisier the estimates are. The pull corrects for estimation error and
addresses the multiple-testing problem that Harvey et al. (2016) raise.
After the correction, 102 of the 170 characteristics, or 60\%, earn a
significantly positive alpha: their posterior characteristic alpha lies
more than 1.96 posterior standard deviations above zero. JKP construct
one specification for each factor and find a significantly positive
alpha for more than 80\% of U.S. factors. The factors of JKP also work
in other countries. For the 92 characteristics that JKP also study, our
share is 74\%.

The posterior predicts which construction choices earn more out of
sample. Every month from December 1993 to November 2025, we estimate the
model on the data up to that month, sort the factors of every
characteristic on their posterior construction premium, and hold the
portfolios over the next month. The factors with the largest posterior
construction premium earn a CAPM alpha of 3.5\% per year higher than the
factors with the smallest (\(t=7.2\)), with a Sharpe ratio of 1.56.
Relative to the five factors of Fama and French (2015), the difference
is 3.2\% per year (\(t=5.8\)).

The construction premium has a trading cost. CRSP begins to report
closing quotes for all exchanges in 1993 (Abdi and Ranaldo 2017). For
every factor and month from January 1994, we reconstruct the holdings of
the long and the short portfolio and measure the turnover, the share of
microcaps, and the cost of trading at half the quoted spread. After
costs at the quoted half-spread, the factors with the largest posterior
construction premium earn 1.6\% per year \emph{less} than the factors
with the smallest (\(t=-2.4\)). The two groups of factors earn the same
alpha at 68\% of the quoted half-spread. The construction premium and
its trading cost fell together. Before costs, the difference between the
factors with the largest and with the smallest posterior construction
premium is 6.3\% per year from 1994 to 2003 and 1.6\% from 2014 to 2025.
Net of costs, this difference is −6.5\% and 0.2\% per year in the same
periods. Trading costs absorb most of the construction premium. The
choices that decide which stocks a factor holds, such as the weighting
scheme, earn their premium in microcaps, which are expensive to trade.
The choices that keep the characteristic up to date earn their premium
by trading more often, and keep part of this premium after costs, except
for characteristics that change fast.

For an investor, two lessons follow. A tilt toward microcaps does not
pay after costs. Keeping the characteristic up to date does pay, unless
the characteristic changes fast. The gain is largest for the middle
third of the characteristics by persistence: after costs, the best
timing choices earn 1.4\% per year more than the worst (\(t=2.6\)).
These characteristics change fast enough that an update earns more than
for the slowest third, and slowly enough that the extra trades cost less
than for the fastest third.

Our first contribution is to the literature on non-standard errors.
{Menkveld et al.} (2024) show that research teams disagree when they
test the same hypotheses on the same data. In asset pricing, Soebhag et
al. (2024) and Walter et al. (2024) show that anomaly returns change
with the construction choices of a portfolio sort. Goudarzi and
Ringgenberg (2026) rebuild five factors across 15 construction choices
and find that the choices move the average return of a factor far more
than its estimated premium on individual stocks. These papers measure
how much estimates disperse, but not how much of the dispersion reflects
differences in the alphas of the factors, the differences that would
remain in an infinitely long sample. Our model splits the dispersion of
the estimated alphas across the factors of a characteristic into
estimation error and differences in alpha, and attributes about 80\% of
this dispersion to estimation error. The differences in alpha come from
choices that move most characteristics in the same direction, so part of
what looks like a non-standard error is a construction premium that
asset pricing has to explain. Unlike Coqueret and Pérignon (2025), who
develop frequentist inference for the average return across the factors
of an anomaly, we model all factors of all characteristics jointly.
Gruber et al. (2026) estimate the stochastic discount factor across the
construction choices of the factors, but do not separate the premium of
a characteristic from the construction premium that the factors earn.

Our second contribution is to the replication of anomalies and their
costs. JKP find that most factors earn a significantly positive alpha on
one specification. Hou et al. (2020) find that 65\% of 452 anomalies
fail a \(t\)-test with NYSE breakpoints and value weights, but only
41.4\% with equal weights and breakpoints from all exchanges. Hou et al.
(2020) attribute the difference to microcaps. Hasler (2023) finds that
the choices of the original studies of 92 predictors earn about 2.8\%
per year more in sample than random choices. Hasler (2025) reads such a
gap for the value premium as the result of a search over construction
choices. Both comparisons rest on estimates that mix the construction
premium with estimation error. Our model separates the two. The switch
of Hou et al. (2020) raises alphas by 0.48\% per year on average and for
87\% of the characteristics. A one-month lag, which Hou et al. (2020) do
not vary, earns 0.25\% per year more than the Fama--French timing of
their annual sorts, and Asness and Frazzini (2013) show that an
up-to-date price matters for the book-to-market factor of Fama and
French (1993) as well. After the correction for estimation error, the
reference factor still earns 0.69\% per year more than its
characteristic alpha on average. Reference factors thus earn
significantly positive alphas partly because the choices of the
reference specification earn a construction premium. Trading costs and
the decline after publication absorb most anomaly returns (Novy-Marx and
Velikov 2016; Chen and Velikov 2023), and Jensen et al. (2026) show that
cost-aware portfolios prefer persistent signals in large assets. Trading
costs also absorb the construction premium: after costs, the factors
whose choices earn the most before costs earn less than the factors
whose choices earn the least. Patton and Weller (2020) find that about
half of the shortfall of mutual funds on value and momentum comes from
holding variants of the original factors. A fund that holds a cheaper
variant of a reference factor can therefore earn less than the reference
factor before costs but as much after costs.

Our third contribution is to the Bayesian estimation of many factor
alphas. Chen and Zimmermann (2020), Avramov et al. (2023), and
Bryzgalova et al. (2023) also use Bayesian methods for many factors, but
each factor enters as a separate asset. In our model, the alpha of a
factor is its characteristic alpha plus the construction premium of the
choices on its specification. All factors of a characteristic share the
characteristic alpha, and all characteristics share the common
construction premium of each choice, so a difference in alpha shows up
in many factors at once, while estimation error does not.

\section{Construction choices and expected returns}\label{sec-theory}

Consider \(N\) assets with excess returns \(r_1,\ldots,r_N\), the
returns in excess of the risk-free rate. Assume that a stochastic
discount factor (SDF) \(m\) prices all assets:
\begin{equation}\protect\phantomsection\label{eq-sdf}{
E(m\,r_i)=0,\qquad i=1,\ldots,N.
}\end{equation} Because
\(E(m\,r_i)=E(m)\,E(r_i)+\operatorname{Cov}(m,r_i)\), Equation
(\ref{eq-sdf}) says that every expected excess return is a covariance
with the SDF: \begin{equation}\protect\phantomsection\label{eq-sdfcov}{
E(r_i)=-\frac{\operatorname{Cov}(m,r_i)}{E(m)}.
}\end{equation} An asset earns a premium when its return is low in the
states in which the SDF is high.

A portfolio of the \(N\) assets delivers such an SDF: a linear function
of the excess return \(r^*\) of the tangency portfolio, the portfolio of
the assets with the highest Sharpe ratio, satisfies Equation
(\ref{eq-sdfcov}) for every asset.\footnote{Stack the excess returns in
  the \(N\times1\) vector \(r\) with mean \(\mu\) and invertible
  covariance matrix \(\Sigma\). The SDF \(m^*=1-\mu'\Sigma^{-1}(r-\mu)\)
  has mean one and \(\operatorname{Cov}(m^*,r)=-\mu\), so \(m^*\)
  satisfies Equation (\ref{eq-sdfcov}). The tangency portfolio has the
  weights \(w^*=\Sigma^{-1}\mu/(\iota_N'\Sigma^{-1}\mu)\), with
  \(\iota_N\) an \(N\times1\) vector of ones, and the excess return
  \(r^*=w^{*\prime}r\), so
  \(m^*=1-(\iota_N'\Sigma^{-1}\mu)\left(r^*-E(r^*)\right)\).
  Substituting \(m^*\) gives
  \(E(r_i)=(\iota_N'\Sigma^{-1}\mu)\operatorname{Cov}(r_i,r^*)\) for
  every asset, and the tangency portfolio itself pins the multiple down
  as \(E(r^*)/\operatorname{Var}(r^*)\).} Substituting this SDF into
Equation (\ref{eq-sdfcov}) gives the canonical beta representation

\begin{equation}\protect\phantomsection\label{eq-sdfbeta}{
E(r_i)=b_i\,E(r^*),
\qquad
b_i=\frac{\operatorname{Cov}(r_i,r^*)}{\operatorname{Var}(r^*)}.
}\end{equation} The beta \(b_i\) is the slope in a regression of the
excess return of asset \(i\) on the excess return of the tangency
portfolio. The expected excess return of the tangency portfolio,
\(E(r^*)\), is the price of risk. The price of risk is the same for
every asset. Assets differ only in their exposure \(b_i\). The
derivation needs no economic assumption beyond the existence of an SDF
that prices all assets, so Equation (\ref{eq-sdfbeta}) holds whether
expected returns compensate for risk or reflect mispricing. Kozak et al.
(2018) make this point for factor models: an SDF built from a few
factors can price the cross-section even when investor sentiment drives
prices. When we speak of risk, we mean the exposure \(b_i\) to the SDF.

A characteristic \(z_i\) is an observable attribute of an asset, such as
its book-to-market ratio. A characteristic predicts returns when the
characteristic tells us something about the beta.\footnote{In Berk et
  al. (1999), the mix of assets in place and growth options sets the
  systematic risk of a firm, and book-to-market tracks this mix. In
  Zhang (2005), value firms hold more capital that they cannot shed when
  demand falls, which makes them riskier when the price of risk is high.
  In Kelly et al. (2019), characteristics serve as instruments for the
  betas of stocks on a few latent factors.} A firm with a high
book-to-market ratio, for example, is often close to distress. Such a
firm loses most when the tangency portfolio return is low and the SDF is
high. The beta of such a firm is therefore high, and the firm earns a
premium.

Write \(E(r_i)=g(z_i)+u_i\), in which \(g(z)\) is the average expected
excess return of the assets with characteristic \(z\). The part \(u_i\)
is unrelated to the characteristic and comes through other channels. On
average, the expected excess return is thus a function of the
characteristic, \(g(z_i)\). A portfolio sort estimates this function
without assuming its shape: the sort groups assets with similar
characteristics and averages their returns, much as a histogram
estimates a density (Cattaneo et al. 2020, 2024). A factor, the top
portfolio minus the bottom portfolio, estimates the difference in
expected excess returns between assets with high and with low
characteristics.

Every factor starts from a characteristic. The book-to-market ratio, for
example, measures value: cheap assets earn higher returns than expensive
assets. A \emph{decision} is a step of the construction at which the
researcher picks one of several options, such as the weighting scheme.
Each decision offers a few \emph{choices}, such as equal or value
weights, or keeping or dropping financial firms. A \emph{specification}
is one choice at every decision. A \emph{factor} is one characteristic
constructed with one specification.

Factor \((f,p)\), characteristic \(f\) constructed with specification
\(p\), is a portfolio of the \(N\) assets that puts weight \(w_{f,p,i}\)
on asset \(i\). The specification fixes how the sort turns into
portfolio weights, such as the breakpoints, the filters, and the
weighting scheme. The weights sum to zero, so the factor is a
self-financing long-short portfolio with return
\(r_{f,p}=\sum_{i=1}^{N}w_{f,p,i}\,r_i\). The expected return of the
factor is the weighted sum of the expected excess returns of its assets.
Substituting gives
\begin{equation}\protect\phantomsection\label{eq-specificationpremium}{
E(r_{f,p})=\sum_{i=1}^{N}w_{f,p,i}\,E(r_i)
=\sum_{i=1}^{N}w_{f,p,i}\,g(z_i)+\sum_{i=1}^{N}w_{f,p,i}\,u_i.
}\end{equation} The first sum is the premium of the characteristic that
the factor captures, and the second sum is what its weights pick up
beyond the characteristic. Every construction choice acts through the
weights, and so through both sums. A size filter or value weights tilt
the factor toward assets with a large or a small \(u_i\). A lag ranks
the assets on an older value of the characteristic, so the factor
captures less of the premium of the characteristic. We call the part of
the expected return that the construction choices add or remove the
\emph{construction premium}.

Two factors \((f,p)\) and \((f,q)\) of the same characteristic can
therefore earn different premia. Write
\(\Delta w_i=w_{f,p,i}-w_{f,q,i}\) for the change in the weight of asset
\(i\). The weight changes sum to zero, as both sets of weights do, so
the difference in expected returns is \(N\) times the covariance across
the \(N\) assets, \(\operatorname{Cov}_N\), of the weight changes with
the expected excess returns:
\begin{equation}\protect\phantomsection\label{eq-specificationdiff}{
E(r_{f,p})-E(r_{f,q})
=\sum_{i=1}^{N}\Delta w_i\,E(r_i)
=N\operatorname{Cov}_N\left(\Delta w_i,E(r_i)\right).
}\end{equation} With the beta representation in Equation
(\ref{eq-sdfbeta}), the difference is
\(E(r^*)\,N\operatorname{Cov}_N\left(\Delta w_i,b_i\right)\): a choice
changes the premium of a factor only when the choice moves weight
between assets with different betas. Only differences in expected
returns across assets matter. A choice raises the expected return of the
factor when the choice moves weight toward assets with above-average
expected returns. A choice matters most when the choice moves much
weight, when expected returns differ widely across assets, and when the
weight moves systematically with the expected return. A choice that
moves weight between assets with the same expected return leaves the
expected return of the factor unchanged.

Equation (\ref{eq-specificationdiff}) also suggests why the construction
premium of a choice can be similar across characteristics. An asset has
the same expected excess return in the factors of every characteristic.
Many choices move weight in the same way whatever the characteristic. A
size filter drops the same small assets from every factor, and equal
weights tilt the long and the short portfolio toward small assets.
Suppose that, for most characteristics, the long and the short portfolio
differ more in expected return among small assets than among large
assets. Equal weights and the absence of a size filter then raise the
expected return of the factors of most characteristics. The construction
premium of a choice has a part common to all characteristics and a part
that depends on how each characteristic sorts the assets.

The choices that keep the characteristic up to date, such as the lag and
the rebalancing frequency, matter most for characteristics that move
fast. Momentum changes from month to month, so an older value ranks the
assets differently, and the factor captures less of the premium of the
characteristic. Book-to-market changes slowly, so an older value ranks
the assets almost the same way. Keeping a fast-moving characteristic up
to date also changes the portfolios more often, so the factor trades
more.

\section{A Bayesian model of characteristics and
specifications}\label{sec-model}

\subsection{Alphas and estimation
errors}\label{alphas-and-estimation-errors}

We measure premia relative to the CAPM: the alpha of a factor is what it
earns beyond what its exposure to the market pays for. The alpha of
asset \(i\), \(\alpha_i=E(r_i)-\beta_i\,E(r^m)\), is the part of the
expected excess return that the market beta \(\beta_i\) does not
explain, with \(r^m\) the excess return of the market. Equations
(\ref{eq-specificationpremium}) and (\ref{eq-specificationdiff}) hold
for alphas as they do for expected excess returns: the same steps go
through with \(\alpha_i\) in place of \(E(r_i)\). In alphas, \(g(z)\) is
the average alpha of the assets with characteristic \(z\), and \(u_i\)
is the rest of the alpha of asset \(i\). The alpha of a factor is thus
the premium of its characteristic plus its construction premium, both
net of market exposure.

Formally, the alpha of factor \((f,p)\) is the intercept in the
regression of its monthly return on the excess market return,
\begin{equation}\protect\phantomsection\label{eq-capm}{
r_{f,p,t}=\alpha_{f,p}+\beta_{f,p}\,r^{m}_{t}+\varepsilon_{f,p,t}.
}\end{equation} Factors of one characteristic hold different stocks with
different weights, so their betas differ. Alpha nets out the part of the
average return that comes from market exposure. The estimated alpha
equals the alpha plus an estimation error,
\(\hat\alpha_{f,p}=\alpha_{f,p}+\xi_{f,p}\). The estimation error is the
average residual over the \(T\) months of the sample,
\(\xi_{f,p}=\frac{1}{T}\sum_{t=1}^{T}\varepsilon_{f,p,t}\). Like JKP, we
treat beta as known and do not model its estimation uncertainty.

\subsection{Many factors, one alpha}\label{sec-pooling}

We start with a single characteristic \(f\) and assume that all its
\(P\) factors share one alpha \(\alpha_f\),
\begin{equation}\protect\phantomsection\label{eq-pooled}{
r_{f,p,t}=\alpha_f+\beta_{f,p}\,r^{m}_{t}+\varepsilon_{f,p,t},
\qquad p=1,\ldots,P.
}\end{equation} The assumption says that construction earns no premium:
no choice changes how the factor covaries with the SDF. Each factor is
then one more measurement of the same premium.

We assume that the residuals are normal and independent over time. The
residuals have the same volatility \(\sigma\) for every factor, and
every pair of factors has the same correlation \(\rho\). Factors of one
characteristic hold many of the same stocks in the same months, so
\(\rho\) can be high. We impose a normal prior on the alpha, with mean
zero, the value the CAPM implies, and variance \(\tau^2\). The prior
standard deviation \(\tau\) says how far from zero a premium can
plausibly be.

The posterior mean is the estimated characteristic alpha, the average
estimated alpha of the factors, pulled toward zero,
\begin{equation}\protect\phantomsection\label{eq-pooledposterior}{
E\left(\alpha_f\mid\hat\alpha_{f,1},\ldots,\hat\alpha_{f,P}\right)
=\kappa\,\frac{1}{P}\sum_{p=1}^{P}\hat\alpha_{f,p},
\qquad
\kappa=\frac{1}{1+\frac{\sigma^2}{T}\,\phi/\tau^2},
\qquad
\phi=\frac{1+(P-1)\rho}{P}.
}\end{equation} We refer to Appendix \ref{sec-proofs} for the derivation
of the posterior.

The weight \(\kappa\) lies between zero and one. The estimation error of
the estimated characteristic alpha, \(\frac{1}{P}\sum_p \xi_{f,p}\), has
variance \(\frac{\sigma^2}{T}\phi\). The estimate is precise when this
variance is small relative to the prior variance \(\tau^2\). Here
\(\phi\) is the share of the variance of a single factor's estimation
error, \(\sigma^2/T\), that survives averaging over the factors.
Averaging removes only the part of the residuals that the factors do not
share. If the residuals were independent across factors, \(\rho=0\),
then \(P\) factors would be as good as \(P\) independent samples, and
\(\phi\) would fall to \(1/P\). If all factors had the same residuals,
\(\rho=1\), then extra factors would add nothing, and \(\phi\) would be
one. For any \(\rho\) between these extremes, \(\phi\) falls toward
\(\rho\) as the number of specifications grows. Many factors of one
characteristic are thus not many samples. More months are different: as
\(T\) grows, \(\sigma^2/T\) and with it the estimation error shrink to
zero, whatever the correlation across factors, as long as the residuals
are independent over time.

The same logic holds when the factors differ in volatility and
correlation. Let \(\Sigma_\xi\) be the general \(P\times P\) covariance
matrix of the estimation errors \(\xi_{f,p}\) of the factors and
\(\iota\) a \(P\times1\) vector of ones. Instead of the simple average
in Equation (\ref{eq-pooledposterior}), the posterior mean then pulls
the weighted average \(\sum_{p=1}^{P}\lambda_p\hat\alpha_{f,p}\) toward
zero. The weights
\(\lambda=(\lambda_1,\ldots,\lambda_P)'=\Sigma_\xi^{-1}\iota/(\iota'\Sigma_\xi^{-1}\iota)\)
sum to one. The same weights define the minimum-variance portfolio of
the estimation errors. The posterior thus combines the factors as an
investor combines assets to diversify risk: the posterior puts more
weight on factors with small estimation errors and on factors whose
estimation errors the other factors do not share. With equal
volatilities and correlations, all weights equal \(1/P\), and the
posterior mean is again Equation (\ref{eq-pooledposterior}).

Some specifications are closer to each other than others. Two
value-weighted factors of a characteristic resemble each other more than
a value-weighted and an equal-weighted factor do. We therefore allow for
a hierarchical model, in which factors differ in alpha while each factor
still learns from the others.

\subsection{Characteristics and specifications
together}\label{characteristics-and-specifications-together}

We now observe \(K\) characteristics instead of one, each constructed
with the same \(P\) specifications, for a total of \(KP\) factors. The
model has two hierarchical levels. At the characteristic level, all
factors of one characteristic share part of their alpha, as in
Section~\ref{sec-pooling}. As in JKP, related characteristics, such as
the different value characteristics, form a theme and share part of
their alpha as well. We use the 13 themes of JKP, such as value,
momentum, or quality. The characteristic alpha thus consists of the
alpha \(a_{j(f)}\) of the theme \(j(f)\) that characteristic \(f\)
belongs to and a characteristic-specific alpha \(s_f\),
\(\alpha_f=a_{j(f)}+s_f\). At the choice level, all factors constructed
with the same choice share part of the construction premium of that
choice. Keeping small firms, for example, may raise the alpha of any
characteristic, whatever the economic idea behind the characteristic.
The construction premium of a choice may also differ across
characteristics: monthly rebalancing may matter more for momentum, whose
characteristic changes quickly, than for book-to-market, whose
characteristic changes slowly.

We assume that the alpha of factor \((f,p)\) is
\begin{equation}\protect\phantomsection\label{eq-split}{
\alpha_{f,p}=\alpha_f+\sum_{d=1}^{D}\gamma_{f,d,c_d(p)}+\nu_{f,p},
\qquad
\gamma_{f,d,c}=\delta_{d,c}+\eta_{f,d,c},
}\end{equation} where \(D\) is the number of decisions, \(c_d(p)\) is
the choice of specification \(p\) at decision \(d\), \(\gamma_{f,d,c}\)
is the \emph{construction premium} of choice \(c\) at decision \(d\) on
characteristic \(f\), and \(\nu_{f,p}\) is the idiosyncratic alpha of
factor \((f,p)\). As Equation (\ref{eq-specificationdiff}) suggests, the
construction premium of a choice on a characteristic consists of a part
that all characteristics share and a part specific to the
characteristic: \(\delta_{d,c}\) is the \emph{common construction
premium} of choice \(c\) at decision \(d\), and \(\eta_{f,d,c}\) is the
\emph{characteristic-specific construction premium} of choice \(c\) at
decision \(d\) on characteristic \(f\).

The construction premium of factor \((f,p)\) is the sum of the
construction premium of each choice on its specification,
\(\sum_{d=1}^{D}\gamma_{f,d,c_d(p)}\). We impose the constraint that, at
every decision, the common construction premium sums to zero over the
choices, and so does the characteristic-specific construction premium.
Every choice appears equally often on the menu, so the construction
premium cancels when we average over all factors of a characteristic.
The idiosyncratic alphas \(\nu_{f,p}\) are independent across factors,
unlike the estimation errors, so their average over the \(P\) factors of
a characteristic is close to zero.

The characteristic alpha \(\alpha_f\) is the part of the alpha that all
factors of characteristic \(f\) share. Consider the \emph{average
factor} of the characteristic, the equal-weighted portfolio of all its
factors. In the model, the alpha of the average factor equals the
characteristic alpha up to an average of idiosyncratic alphas that is
close to zero. The average factor is itself a portfolio of the assets,
so Equation (\ref{eq-specificationpremium}) applies to the average
factor as well. The characteristic alpha therefore depends on the menu
of choices.

In the language of regressions, the model explains the alpha of every
factor with dummies for its theme, its characteristic, each of its
choices, and each of its choices interacted with its characteristic. The
prior pulls the coefficients of each set of dummies toward zero, with a
strength that the data determine. We provide details on the estimation
in Appendix \ref{sec-eb}.

To illustrate, suppose factor \((f,p)\) is book-to-market constructed
with capped value weights. Part of the alpha of this factor is the alpha
of the value theme, and part is specific to book-to-market. Together,
the two parts form \(\alpha_f\). The construction premium of capped
value weights adds to \(\alpha_f\), and so does the construction premium
of every other choice on specification \(p\). Part of the construction
premium of capped value weights is common to all characteristics. The
other part is specific to book-to-market.

Finally, the idiosyncratic alpha \(\nu_{f,p}\) is the alpha unique to
this characteristic constructed with this specification. The
idiosyncratic alpha captures what the characteristic alpha and the
construction premium of each choice leave out, namely choices that
matter jointly. Equal weighting, for example, may matter more without a
size filter, because the smallest stocks then receive large weights. The
sort and the weighting also matter jointly: a double sort on size raises
the weight of small stocks under value weights and lowers this weight
under equal weights (Section~\ref{sec-choice-effects}).

The prior treats the five parts of the alpha as normal with mean zero:
\[
\begin{gathered}
a_j\sim N(0,\tau_a^2),\qquad
s_f\sim N(0,\tau_s^2),\qquad
\delta_{d,c}\sim N(0,\psi^2),\\
\eta_{f,d,c}\sim N(0,\psi_{s,d}^2),\qquad
\nu_{f,p}\sim N(0,\sigma_\nu^2),
\end{gathered}
\] for the theme alphas, the characteristic-specific alphas, the common
construction premium of each choice, the characteristic-specific
construction premium of each choice at decision \(d\), and the
idiosyncratic alphas. All draws are independent. We then subtract from
the construction premium of each choice its mean over the choices at the
same decision, so that the construction premium sums to zero at every
decision. The zero means state that a characteristic earns no alpha, as
the CAPM implies, and that a choice does not move premia. Stack the
\(KP\) factor alphas in the vector \(\alpha\), and let
\(\Omega=\operatorname{Var}(\alpha)\) be their prior covariance matrix.
The prior covariance of two factors counts what they share: \(\tau_a^2\)
if their characteristics belong to the same theme, and \(\tau_s^2\) more
if they belong to the same characteristic. Every choice that the two
specifications share raises the prior covariance through the common
construction premium of the choice, and more so if the two factors also
belong to the same characteristic.

The estimated alphas equal the alphas plus the estimation errors,
\(\hat\alpha=\alpha+\xi\), where \(\xi\) stacks the average residuals
\(\xi_{f,p}\) of Equation (\ref{eq-capm}). The estimation errors are
normal with \(KP\times KP\) covariance matrix \(\Sigma_\xi\). The
estimation error \(\xi\) and the idiosyncratic alpha \(\nu\) are
different objects: \(\nu\) is part of the alpha and remains as the
sample grows, while \(\xi\) shrinks as the sample grows. The following
result gives the posterior.

\begin{proposition}[]\protect\hypertarget{prp-posterior}{}\label{prp-posterior}

The posterior of the vector of alphas is normal with mean
\begin{equation}\protect\phantomsection\label{eq-postmean}{
E\left(\alpha\mid\hat\alpha\right)
=\left(\Omega^{-1}+\Sigma_\xi^{-1}\right)^{-1}\Sigma_\xi^{-1}\hat\alpha.
}\end{equation}

\end{proposition}

The posteriors of the characteristic alphas and of the common
construction premium of each choice, the objects we study in
Section~\ref{sec-results}, follow in the same way. Let
\(\alpha^{\mathrm{characteristic}}\) stack the \(K\) characteristic
alphas \(\alpha_f\) and \(\delta\) the common construction premium
\(\delta_{d,c}\) of every choice at every decision, where decision \(d\)
offers \(C_d\) choices.

\begin{proposition}[]\protect\hypertarget{prp-parts}{}\label{prp-parts}

The posteriors of the characteristic alphas and of the common
construction premium are normal with means
\begin{equation}\protect\phantomsection\label{eq-partsmean}{
\begin{aligned}
E\left(\alpha^{\mathrm{characteristic}}\mid\hat\alpha\right)
&=\operatorname{Cov}\left(\alpha^{\mathrm{characteristic}},\hat\alpha\right)\left(\Omega+\Sigma_\xi\right)^{-1}\hat\alpha,\\
E\left(\delta\mid\hat\alpha\right)
&=\operatorname{Cov}\left(\delta,\hat\alpha\right)\left(\Omega+\Sigma_\xi\right)^{-1}\hat\alpha,
\end{aligned}
}\end{equation} with the prior covariances
\begin{equation}\protect\phantomsection\label{eq-partscov}{
\operatorname{Cov}\left(\alpha^{\mathrm{characteristic}},\hat\alpha\right)=\left(\tau_a^2MM'+\tau_s^2I_K\right)Z',
\qquad
\operatorname{Cov}\left(\delta,\hat\alpha\right)=\psi^2HX'.
}\end{equation}

\end{proposition}

In Equation (\ref{eq-partscov}), the matrix \(Z\) records the
characteristic of each factor, \(M\) the theme of each characteristic,
and \(X\) the choices of each factor, and \(H\) centers the construction
premium at each decision on its mean over the choices. We refer to
Appendix \ref{sec-proofs} for the definitions of these matrices, the
posterior variances, and the proofs of Proposition~\ref{prp-posterior}
and Proposition~\ref{prp-parts}.

The posterior uses all \(KP\) estimated alphas. The other factors of the
same characteristic tell us whether the characteristic earns alpha at
all. The other characteristics constructed with the same choice tell us
whether the choice moves premia in general. The estimated alpha of the
factor itself tells us whether this characteristic constructed with this
specification is especially good or bad. Learning from all factors at
once also makes every posterior variance smaller than the posterior
variance from one factor alone.

A longer sample and more specifications help in different ways. As the
sample grows longer, the estimation errors \(\xi\) vanish, and the
posterior approaches the estimated alphas \(\hat\alpha\): in Equation
(\ref{eq-postmean}), \(\Sigma_\xi^{-1}\) grows without bound while
\(\Omega^{-1}\) stays fixed, because the prior covariance matrix
\(\Omega\) is invertible. The dispersion of the alphas across the
factors of a characteristic does not vanish. In the language of
{Menkveld et al.} (2024), our specifications play the role of research
teams, and the dispersion of the alphas of their factors is a
non-standard error that does not shrink with the sample. More
specifications, whether from more choices at the same decisions or from
more decisions, do not remove the part of the estimation error that the
factors of a characteristic share, so the characteristic alphas remain
uncertain. Because of the shared estimation error, the posterior pulls
the characteristic alphas toward zero much more than with independent
factors. The construction premium of a choice, however, is a difference
between the alphas of factors of the same characteristic. Two factors
whose specifications differ in one choice hold largely the same stocks
in the same months, so most of their residuals are the same, and this
common part drops out of the difference between their estimated alphas.
The difference carries much less estimation error than either factor,
and every characteristic adds evidence on the choice.

The pull toward zero is JKP's correction for multiple testing. Harvey et
al. (2016) show that a search over many factors produces large
\(t\)-statistics by chance and raise the hurdle for a new factor. The
posterior answers the same problem by pulling toward zero. Among 170
characteristics, some estimates look large by luck. The dispersion of
all characteristic alphas sets the bar for each characteristic alpha,
and the dispersion of the construction premium across choices sets the
bar for the construction premium of each choice. When the estimate is
noisy, the posterior stays near zero, so false discoveries are rare.
When the estimate is precise, the posterior moves to the estimate.

\section{Data}\label{sec-data}

We use data from the Tidy Finance Factor Library (Frey et al. 2026a,
2026b). The library constructs factors from the characteristics in the
Open Source Asset Pricing data of Chen and Zimmermann (2022), with stock
returns from CRSP (Center for Research in Security Prices 2026). The
library constructs the factors of every characteristic with every
specification on the menu of 11 decisions in Table~\ref{tbl-menu},
23,040 specifications in total. We use 170 of the quantitative
characteristics of the library, so our sample contains 3,916,800
factors.\footnote{We leave out nine characteristics. A double sort on
  size cannot sort on size a second time, so the menu of size differs
  from that of all other characteristics. For R\&D capital-to-assets and
  for the probability of informed trading, the library lacks the factors
  of some specifications. For six characteristics, Fama--French timing
  and a one-month lag give the same factors, so the model cannot
  separate the two timing choices.} The factor returns are monthly and
run from July 1960 to December 2025, 786 months in total. The library
ends in December 2025, when the Open Source Asset Pricing data end. A
factor that cannot be traded in a month earns a zero excess return in
that month. We keep these zero returns, so all characteristics share one
sample of 786 months.

\begin{longtable}[]{@{}
  >{\raggedright\arraybackslash}p{(\linewidth - 2\tabcolsep) * \real{0.2838}}
  >{\raggedright\arraybackslash}p{(\linewidth - 2\tabcolsep) * \real{0.7162}}@{}}
\caption{\textbf{The menu of construction decisions.} \newline Each row
is one decision in the construction of a factor, with the choices it
offers. A specification picks one choice at every decision, and the menu
contains every combination, 23,040 specifications per characteristic.
The size filter and the minimum stock price drop stocks before the sort;
the breakpoint exchanges and the breakpoint size threshold determine
which stocks set the breakpoints; the sort is either a single sort on
the characteristic or a double sort on size and the
characteristic.}\label{tbl-menu}\tabularnewline
\toprule\noalign{}
\begin{minipage}[b]{\linewidth}\raggedright
Decision
\end{minipage} & \begin{minipage}[b]{\linewidth}\raggedright
Choices
\end{minipage} \\
\midrule\noalign{}
\endfirsthead
\toprule\noalign{}
\begin{minipage}[b]{\linewidth}\raggedright
Decision
\end{minipage} & \begin{minipage}[b]{\linewidth}\raggedright
Choices
\end{minipage} \\
\midrule\noalign{}
\endhead
\bottomrule\noalign{}
\endlastfoot
Size filter & none; drop stocks below the 20th NYSE size percentile \\
Financial firms & keep; drop \\
Utilities & keep; drop \\
Minimum stock price & none; drop stocks with a price below \$5 \\
Breakpoint exchanges & NYSE; all exchanges \\
Breakpoint size threshold & all stocks; only stocks above the 20th size
percentile \\
Number of portfolios & 3; 5; 10 \\
Sort & univariate; dependent double sort with 2 or 5 size groups;
independent double sort with 2 or 5 size groups \\
Characteristic lag & 1, 3, or 6 months; Fama--French timing \\
Rebalancing & monthly; annual \\
Weighting & equal; value; value with market capitalization capped at the
80th percentile of NYSE stocks \\
\end{longtable}

The decisions cover the sample of stocks, the breakpoints, the
portfolios, the timing,\footnote{A lag of one, three, or six months uses
  the latest value of the characteristic that has been public for at
  least that long. If that value is missing, the stock has no
  characteristic in that month. Fama--French timing updates the
  characteristic once a year, in July, with its latest value that became
  public by the end of June, and keeps this value until the following
  June, following the July-to-June convention of Fama and French (1993).
  For annual accounts, this value comes from the fiscal year that ends
  in the previous calendar year. Each factor is a long--short portfolio
  that buys the top portfolio of the sort and sells the bottom one. As
  in JKP, the long side holds the stocks that the study introducing the
  characteristic finds to earn more, as Chen and Zimmermann (2022)
  record it. For both beta characteristics, Chen and Zimmermann (2022)
  go long the stocks with high beta. We follow JKP and go long the
  stocks with low beta, which earn higher CAPM alphas (Frazzini and
  Pedersen 2014). The reference specifications of the two beta
  characteristics go long low beta as well.} and the weights.

For each characteristic, we also determine the specification closest to
the original study, the \emph{reference specification}. We call the
factor on the reference specification the \emph{reference factor}. The
reference specification follows the documentation and code of Chen and
Zimmermann (2022), which approximate the choices of the original study.
For 66 characteristics, the menu contains the exact specification of the
original study. Appendix \ref{sec-library} describes how we map the
other characteristics onto the menu.

We assign every characteristic to one of the 13 themes of JKP: accruals,
debt issuance, investment, low leverage, low risk, momentum, profit
growth, profitability, quality, seasonality, short-term reversal, size,
and value. For 92 of our 170 characteristics, JKP study the same
characteristic or a close variant, and our characteristic inherits the
theme of JKP. Appendix \ref{sec-library} describes how we assign the
other 78 characteristics to themes by the correlations of their CAPM
residuals.

Like JKP, we scale every factor so that its monthly residual volatility
is \(10\%/\sqrt{12}\), or 10\% per year. A long--short portfolio costs
nothing to set up, so its leverage is arbitrary. Doubling all positions
doubles both the alpha and the residual volatility, and leaves their
ratio unchanged. This ratio, the alpha divided by the residual
volatility, is the information ratio of the factor. After scaling,
alphas differ across factors only because information ratios differ: an
alpha of 1\% per year means an information ratio of 0.10. The same prior
variances for all characteristics thus express the belief that
characteristics are similar in their information ratios. Without
scaling, the prior would treat a levered version of a factor as a more
promising factor.

We estimate the alpha of each factor by an ordinary least squares
regression of its monthly return on a constant and the excess return of
the value-weighted CRSP market (French 2026) over the full sample.

Table~\ref{tbl-alphas} describes the 3,916,800 estimated alphas. The
estimated alphas of all factors average 2.9\% per year, and 85\% of the
alphas are positive. We judge significance with the posterior of
Section~\ref{sec-model} rather than with the \(t\)-statistic of each
factor on its own. We call an alpha \emph{significantly positive} when
its posterior mean lies more than 1.96 posterior standard deviations
above zero, so that the posterior probability of a positive alpha
exceeds 97.5\%. An alpha is \emph{significantly negative} when its
posterior mean lies as far below zero. Under the posterior, only 57\% of
the factors have a significantly positive alpha, and 1\% a significantly
negative one. A researcher who picks one specification at random is thus
about as likely to find a premium as not. A quarter of the factors earn
less than 0.9\% per year. The reference factors earn 5.8\% per year on
average, and a quarter of them earn more than 8.1\% per year. The
posterior alpha of the reference factor is significantly positive for
71\% of the characteristics.

Average alphas differ widely across themes. Panel B of
Table~\ref{tbl-alphas} reports the estimated alphas of all factors by
theme. The average alpha ranges from 5.5\% per year for debt issuance to
0.2\% per year for low leverage. Within a theme, the alphas of all
factors still have a standard deviation of 1.9\% per year to 3.1\% per
year, because both the characteristics of a theme and the factors of a
characteristic differ.

\begin{table}

\caption{\label{tbl-alphas}\textbf{Estimated CAPM alphas.}\newline  The
table reports the distribution of the estimated CAPM alphas from July
1960 to December 2025, in \% per year. Every factor is scaled to a
residual volatility of 10\% per year. The columns report the number of
alphas, their mean and standard deviation, and their 5th, 25th, 50th,
75th, and 95th percentiles. Panel A covers all 3,916,800 factors of all
characteristics, the reference factor of every characteristic, and the
average factor of every characteristic, whose alphas are the estimated
characteristic alphas. For the reference and the average factors, the
statistics are over the 170 characteristics. Panel B covers all factors
by JKP theme, with the number of characteristics of the theme in
parentheses. Themes are sorted by their mean alpha.}

\centering{

\small

\begin{tabular*}{\textwidth}{@{\extracolsep{\fill}}lrrrrrrrr}
\toprule
Alphas (\% per year) & N & Mean & SD & P5 & P25 & P50 & P75 & P95\\
\midrule
\multicolumn{9}{@{}l}{\textit{Panel A: All factors, reference factors, and average factors}}\\
All factors & 3,916,800 & 2.9 & 2.8 & −1.4 & 0.9 & 2.8 & 4.7 & 7.6\\
Reference factors & 170 & 5.8 & 3.6 & 0.9 & 3.2 & 5.3 & 8.1 & 11.7\\
Average factors & 170 & 2.9 & 2.3 & −0.4 & 1.0 & 2.9 & 4.7 & 6.6\\
\addlinespace
\multicolumn{9}{@{}l}{\textit{Panel B: All factors by theme}}\\
Debt Issuance (5) & 115,200 & 5.5 & 2.1 & 2.1 & 4.3 & 5.4 & 6.7 & 8.9\\
Investment (17) & 391,680 & 4.8 & 2.3 & 1.4 & 3.0 & 4.7 & 6.3 & 8.7\\
Low Risk (23) & 529,920 & 4.2 & 2.4 & 0.2 & 2.7 & 4.3 & 5.5 & 8.4\\
Quality (8) & 184,320 & 4.1 & 3.1 & −0.4 & 1.8 & 3.9 & 6.1 & 9.7\\
Value (29) & 668,160 & 3.7 & 2.0 & 0.9 & 2.3 & 3.5 & 4.8 & 7.3\\
Profitability (7) & 161,280 & 3.4 & 2.2 & 0.1 & 1.9 & 3.2 & 4.5 & 7.8\\
Accruals (6) & 138,240 & 2.6 & 1.9 & −0.3 & 1.0 & 2.7 & 4.1 & 5.5\\
Momentum (23) & 529,920 & 2.3 & 2.7 & −1.5 & 0.3 & 1.9 & 3.9 & 7.0\\
Profit Growth (11) & 253,440 & 2.1 & 2.5 & −1.6 & 0.3 & 2.0 & 3.8 & 6.2\\
Size (6) & 138,240 & 1.5 & 2.5 & −2.6 & −0.2 & 1.5 & 3.3 & 5.7\\
Seasonality (9) & 207,360 & 1.5 & 2.8 & −2.9 & −0.4 & 1.2 & 3.7 & 5.8\\
Short-Term Reversal (5) & 115,200 & 0.6 & 2.2 & −3.7 & −0.7 & 0.6 & 2.0 & 3.8\\
Low Leverage (21) & 483,840 & 0.2 & 2.2 & −4.0 & −0.8 & 0.1 & 1.2 & 3.8\\
\bottomrule
\end{tabular*}

}

\end{table}%

The average factors in Panel A of Table~\ref{tbl-alphas} give the
estimated characteristic alphas, which average 2.9\% per year. For the
median characteristic, the estimated alphas of its factors have a
standard deviation of 1.4\% per year, almost half of the average
characteristic alpha. Figure~\ref{fig-ridges} in Appendix
\ref{sec-ridges} shows the distribution of the estimated alphas across
the factors of each characteristic. The reference factor tends to sit
high in the distribution of its characteristic: its estimated alpha
exceeds the median of the factors of the characteristic for 88\% of the
characteristics, and for the median characteristic it lies at the 95th
percentile.

\section{Results}\label{sec-results}

We estimate the model of Section~\ref{sec-model} on the full sample and
set the prior variances by empirical Bayes, for which Appendix
\ref{sec-eb} provides the details. Section~\ref{sec-choice-effects}
shows that the construction premium is large and that most
characteristics share the construction premium of a choice.
Section~\ref{sec-characteristic-alphas} shows that, in our model, most
of the dispersion across the factors of a characteristic is estimation
error, and that the characteristic alphas of more than half of the
characteristics and of most themes stay positive once we correct for
estimation error. Section~\ref{sec-out-of-sample} shows that the
posterior predicts which factors and which characteristics earn more out
of sample: factors with a large posterior construction premium and
characteristics with a high posterior characteristic alpha keep earning
more. Section~\ref{sec-costs} shows that trading costs at the quoted
half-spread absorb most of the construction premium: the premium that
small stocks add and, for characteristics that change fast, the premium
of an up-to-date characteristic.

\subsection{The construction premium is large and common to most
characteristics}\label{sec-choice-effects}

\begin{figure}[htbp]

\centering{

\includegraphics[width=1\linewidth,height=\textheight,keepaspectratio]{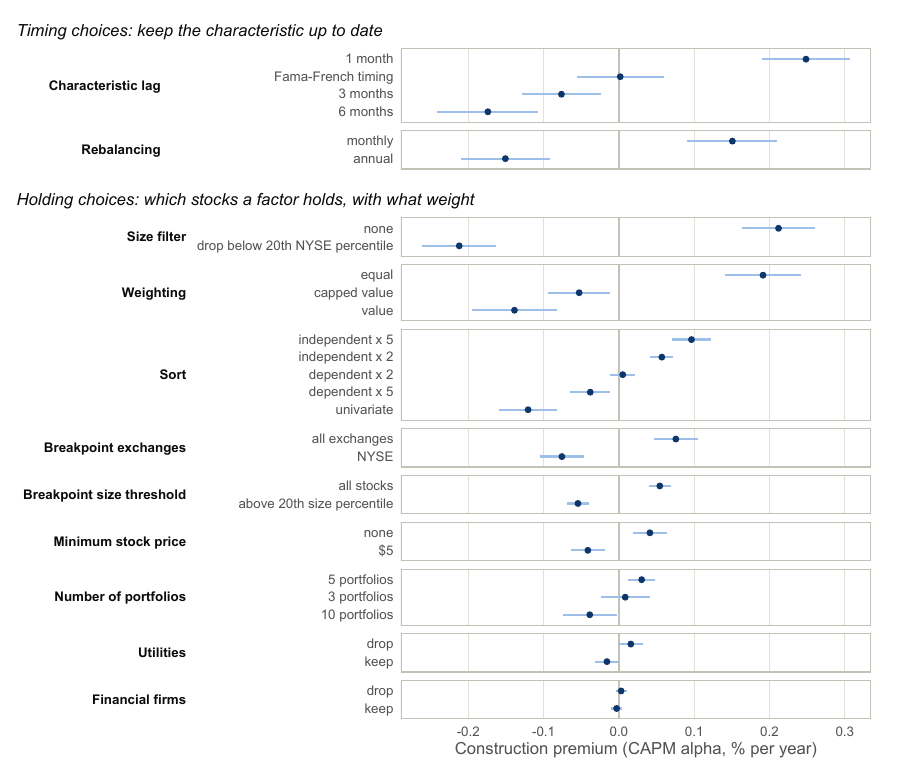}

}

\caption{\label{fig-choices}\textbf{Common construction premium.}\newline  Dark
blue dots (\textcolor[HTML]{0D366B}{$\bullet$}) show the posterior mean
of the common construction premium \(\delta_{d,c}\) of each choice and
pale blue bars its 95\% credible interval. The decisions form two
blocks, the timing choices, which keep the characteristic up to date,
and the holding choices, which decide which stocks a factor holds and
with what weight. Within a block, the decisions are sorted by the range
of the common construction premium across their choices. The
construction premium is in \% per year of CAPM alpha, relative to the
average over all choices at the same decision. The sample runs from July
1960 to December 2025.}

\end{figure}

Figure~\ref{fig-choices} shows the posterior mean of the common
construction premium \(\delta_{d,c}\) of every choice, the part of the
construction premium of the choice that all characteristics share. We
measure the construction premium of a choice relative to the average
over all choices at the same decision, so at every decision, the
construction premium averages zero across the choices. A positive
construction premium means that the choice raises the alpha of a
characteristic above what the average choice at the decision earns. The
common construction premium is largest for the choices that decide how
up to date the characteristic is, and for the choices that decide which
stocks the portfolio holds and with what weight.

The first kind of choices, the \emph{timing choices}, are the lag of the
characteristic and the rebalancing frequency. A one-month lag of the
characteristic raises alpha by 0.25\% per year relative to the average
over all lags. A six-month lag lowers alpha by 0.17\% per year. Monthly
rebalancing raises alpha by 0.15\% per year relative to the average of
monthly and annual rebalancing. Annual rebalancing keeps the July
ranking for twelve months, so the ranking grows older over the year. The
book-to-market specification of Fama and French (1993), for example,
rebalances once a year and sorts on a book-to-market ratio whose price
is 6 to 18 months old.

The second kind of choices, the \emph{holding choices}, include the size
filter and the weighting, which decide how much weight small stocks
receive. Keeping the stocks below the 20th NYSE size percentile
increases alpha by 0.42\% per year relative to dropping these stocks.
Equal weights increase alpha by 0.19\% per year. The sort and the
breakpoint exchanges also decide how much weight small stocks receive. A
double sort on size gives every size group the same weight, so the
construction premium of a double sort depends on the weighting. Under
value weights, a univariate sort puts almost no weight on small stocks,
and a double sort raises their weight. Under equal weights, a univariate
sort gives small stocks a large weight, because small stocks are many,
and a double sort lowers their weight. Two of the three weighting
schemes weight by value, so on average a univariate sort lowers alpha by
0.12\% per year relative to the average over all sorts. The model adds
up the construction premium of every choice, so the construction premium
of the sort averages over the three weighting schemes. Breakpoints from
all exchanges put more small stocks into the extreme portfolios than
NYSE breakpoints do. Breakpoints from all exchanges raise alpha by
0.08\% per year relative to the average over the two. Breakpoints from
all stocks, instead of only the stocks above the 20th size percentile,
raise alpha by 0.05\% per year. For the number of portfolios, the
treatment of financial firms, the treatment of utilities, and the
minimum stock price, the common construction premium of every choice
stays below 0.05\% per year.

The construction premium of a specification is the sum of the
construction premium of each choice on the specification. Taking at
every decision the choice with the largest common construction premium
gives a specification on which a factor earns 1.1\% per year more than
the average factor. Taking the choice with the smallest common
construction premium gives a specification on which a factor earns 1.0\%
per year less. Of the gap of 2.1\% per year, the lag of the
characteristic and the rebalancing frequency account for 0.7\% per year,
and the size filter, the weighting, and the other choices that decide
which stocks the portfolio holds account for 1.4\% per year.

For most characteristics, the characteristic-specific construction
premium does not undo the common construction premium of these choices.
Figure~\ref{fig-choice-characteristics} in Appendix
\ref{sec-characteristic-effects} shows the posterior mean of the
construction premium \(\gamma_{f,d,c}\) of every choice on every
characteristic. A one-month lag raises the alpha of 88\% of the
characteristics, and equal weights raise the alpha of 87\%.

On smaller menus, which offer fewer choices, the construction premium of
a choice stays close to its construction premium on the full menu
(Appendix \ref{sec-menus}). Across choices and smaller menus, the
construction premium on a smaller menu correlates 0.97 with the
construction premium on the full menu.

Construction matters about as much as the characteristic. The gap of
2.1\% per year rests on the common construction premium, so this gap
compares the same best and worst specification for every characteristic.
Every characteristic also has a best and a worst specification of its
own. At every decision, the best specification of a characteristic takes
the choice with the largest construction premium \(\gamma_{f,d,c}\) on
that characteristic, and the worst specification the choice with the
smallest. For 64\% of the characteristics, the gap in alpha between the
factors on the best and on the worst specification exceeds the posterior
characteristic alpha in size, regardless of whether that alpha is
positive or negative. Both the gap and the characteristic alpha are
posterior means, so neither contains the estimation error of a single
factor.

\subsection{Most characteristic alphas survive estimation
error}\label{sec-characteristic-alphas}

\begin{figure}[htbp]

\centering{

\pandocbounded{\includegraphics[keepaspectratio]{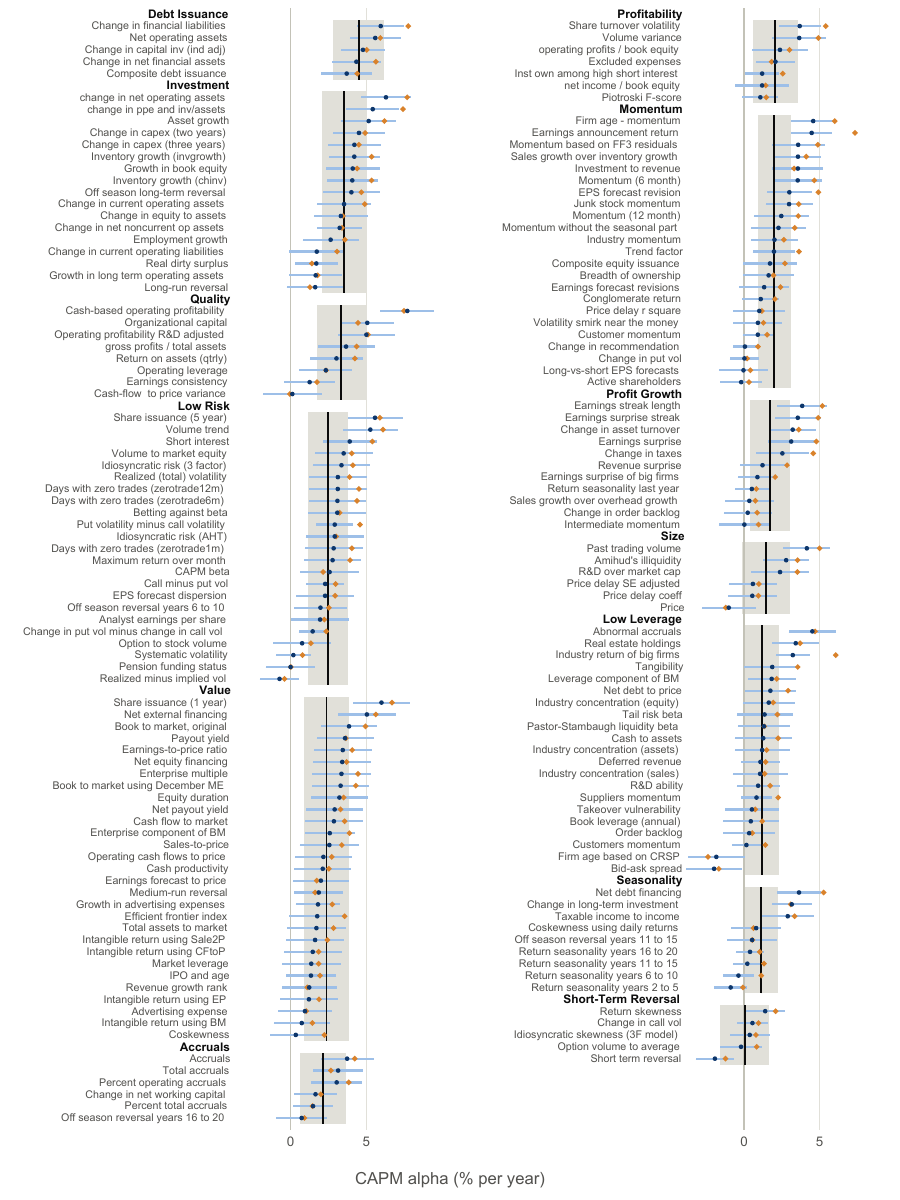}}

}

\caption{\label{fig-characteristic-alphas}\textbf{Posterior characteristic alphas by theme.}\newline  Every
row is one characteristic. Characteristics are grouped by JKP theme,
named in bold above its characteristics, with the themes sorted by their
posterior theme alpha, from the highest at the top left to the lowest at
the bottom right, and the characteristics within a theme sorted the same
way by their posterior characteristic alpha. Dark blue dots
(\textcolor[HTML]{0D366B}{$\bullet$}) show the posterior characteristic
alphas, and bars their 95\% credible intervals. Orange diamonds
(\textcolor[HTML]{D9822B}{$\blacklozenge$}) show the posterior alphas of
the reference factors. The vertical line in each theme marks the
posterior theme alpha, and the shaded band its 95\% credible interval.
All alphas are CAPM alphas in \% per year, from July 1960 to December
2025.}

\end{figure}

Figure~\ref{fig-characteristic-alphas} shows the posterior
characteristic alphas, the posterior means of \(\alpha_f\), grouped by
theme, together with the posterior alphas of the reference factors. For
102 of the 170 characteristics, the posterior characteristic alpha is
significantly positive. The posterior pulls every characteristic alpha
toward the alpha of its theme, and the theme alphas toward zero. Of the
13 themes, 10 have a significantly positive posterior theme alpha. Of
the 92 characteristics that JKP also study, 74\% earn a significantly
positive posterior characteristic alpha, against 44\% of the remaining
78 characteristics.

In our model, most of what separates the estimated alphas of the factors
of a characteristic is estimation error. The estimated alpha of a factor
is its alpha plus an estimation error,
\(\hat\alpha_{f,p}=\alpha_{f,p}+\xi_{f,p}\). Across the factors of a
characteristic, the standard deviation of the estimated alphas in
Figure~\ref{fig-ridges} has a median of 1.37\% per year. In the model,
the alphas of the factors,
\(\alpha_{f,p}=\alpha_f+\sum_d\gamma_{f,d,c_d(p)}+\nu_{f,p}\), differ
only through the construction premium and the idiosyncratic alphas. For
the common construction premium, we use the posterior means. For the
characteristic-specific construction premium and the idiosyncratic
alphas, the empirical Bayes estimates of their dispersion give how much
these parts vary across the factors of a characteristic. Together, the
three parts give the alphas of the factors a standard deviation of only
0.61\% per year across the factors of a characteristic. The variance of
the alphas is thus \((0.61/1.37)^2\), or about 20\%, of the variance of
the estimated alphas, and estimation error makes up the other 80\% for
the median characteristic.

In the model, the idiosyncratic alphas are close to zero, with a
dispersion of \(\sigma_\nu=0.01\)\% per year. The model describes the
23,040 factor alphas of a characteristic with only 19 free parameters,
the characteristic alpha and the construction premium of each choice,
and these parameters explain almost all differences in alpha between the
factors of a characteristic. Out of sample, however, the estimated
alphas overstate the differences between factors by less than the model
implies. If estimation error made up 80\% of the variance of the
estimated alphas, a factor would earn about 0.20 times its estimated
alpha relative to the average factor in the following month.
Section~\ref{sec-out-of-sample} shows that a factor earns 0.58 times
instead. The model thus counts some lasting differences between factors
as estimation error, and 80\% is an upper bound on the share of
estimation error.

The reference factors, the diamonds in
Figure~\ref{fig-characteristic-alphas}, show what estimation error means
for the original studies. In Table~\ref{tbl-alphas}, the estimated
alphas of the reference factors average 5.8\% per year. The posterior
alphas of the reference factors average 2.9\% per year. The model
attributes 49\% of the average estimated alpha of the reference factors
to estimation error. The reference factors still earn more than their
characteristic alphas. The posterior alpha of a reference factor, the
posterior mean of \(\alpha_f+\sum_d\gamma_{f,d,c_d(p)}+\nu_{f,p}\),
exceeds the posterior characteristic alpha for 90\% of the
characteristics, by 0.69\% per year on average. The difference is the
posterior construction premium of the reference factor. The posterior
alpha of the reference factor is significantly positive for 120
characteristics. For 22 characteristics, the posterior alpha of the
reference factor is significantly positive and the posterior
characteristic alpha is not, and for 4 characteristics the reverse
holds. One of these characteristics is medium-run reversal: buying past
losers and selling past winners earns a significantly positive posterior
characteristic alpha, as De Bondt and Thaler (1985) find, but the
reference factor does not. A single factor, however, also carries the
uncertainty of its construction premium, so the posterior standard
deviation of the alpha of the reference factor exceeds that of the
characteristic alpha, by 6\% for the median characteristic.

\subsection{The construction premium and characteristic alphas persist
out of sample}\label{sec-out-of-sample}

Section~\ref{sec-choice-effects} and
Section~\ref{sec-characteristic-alphas} use the full sample, so their
estimates rest on information that an investor would not have known at
the time. We check out of sample whether the posterior picks, in real
time, the factors and the characteristics that earn more later, and
whether the posterior predicts how much more these factors earn. Every
month from December 1993 to November 2025, we estimate the posterior on
the months up to that month. With each estimate, we sort the factors of
every characteristic on their posterior construction premium, and the
characteristics on their posterior characteristic alpha, into ten
portfolios each. We hold the portfolios over the next month. The 384
holding months run from January 1994 to December 2025.
Table~\ref{tbl-sorts} reports the mean returns, Sharpe ratios, and
alphas of the portfolios of factors. We use Newey--West \(t\)-statistics
(Newey and West 1987) with 12 lags for all tests of this section.

\begin{table}

\caption{\label{tbl-sorts}\textbf{Out-of-sample portfolio sorts.}\newline  Every
month from December 1993 to November 2025, we estimate the model of
Section~\ref{sec-model} on the months up to that month, sort the 23,040
factors of every characteristic into ten portfolios by their posterior
construction premium, and hold the portfolios over the next month, from
January 1994 to December 2025. A portfolio holds 2,304 factors of every
characteristic; the return of a portfolio is the return of these factors
minus that of the average factor of the characteristic, averaged over
the characteristics. Every factor is scaled to a residual volatility of
10\% per year, here with the months up to the formation date only, so
the scaling uses no later information. High minus low is the highest
minus the lowest portfolio. The columns report the annualized mean
return, the annualized Sharpe ratio, and the alphas relative to the CAPM
and to the three- and five-factor models (Fama and French 1993, 2015),
in \% per year, with Newey--West \(t\)-statistics with 12 lags in
parentheses.}

\centering{

\small
\begin{tabular*}{\textwidth}{@{\extracolsep{\fill}}lrrrrr}
\toprule
 & & & \multicolumn{3}{c}{Alpha (\% per year)} \\
\cmidrule(l){4-6}
Portfolio & Mean & Sharpe & CAPM & FF3 & FF5 \\
\midrule
1 (lowest) & −1.1 (−4.9) & −1.01 & −1.3 (−5.9) & −1.3 (−5.9) & −1.1 (−4.5) \\
2 & −0.8 (−5.7) & −1.30 & −0.9 (−6.6) & −0.9 (−6.6) & −0.8 (−5.4) \\
3 & −0.6 (−6.6) & −1.57 & −0.7 (−7.2) & −0.6 (−7.5) & −0.6 (−6.5) \\
4 & −0.5 (−7.9) & −1.85 & −0.5 (−8.5) & −0.5 (−9.2) & −0.5 (−8.2) \\
5 & −0.3 (−8.3) & −1.91 & −0.4 (−9.4) & −0.3 (−9.4) & −0.3 (−8.6) \\
6 & −0.1 (−5.5) & −0.87 & −0.1 (−4.8) & −0.1 (−5.7) & −0.1 (−5.6) \\
7 & 0.1 (2.2) & 0.35 & 0.2 (3.6) & 0.1 (4.3) & 0.1 (2.5) \\
8 & 0.4 (4.6) & 0.85 & 0.5 (5.8) & 0.5 (6.7) & 0.4 (4.9) \\
9 & 0.9 (6.0) & 1.38 & 1.0 (7.0) & 1.0 (7.1) & 0.9 (5.8) \\
10 (highest) & 2.0 (7.2) & 2.05 & 2.2 (8.0) & 2.1 (7.8) & 2.1 (6.8) \\
\addlinespace
High minus low & 3.1 (6.3) & 1.56 & 3.5 (7.2) & 3.4 (7.1) & 3.2 (5.8) \\
\bottomrule
\end{tabular*}

}

\end{table}%

Table~\ref{tbl-sorts} shows that \emph{the construction premium
persists}. Each month, we sort the 23,040 factors of every
characteristic into ten portfolios by their posterior construction
premium, so every characteristic has ten portfolios. From the return of
each portfolio, we subtract the return of the average factor of the same
characteristic. Averaging this difference across characteristics gives
one return per portfolio and month in which every characteristic has the
same weight. The return of the average factor thus drops out, and only
the construction premium remains. The portfolio of the factors with the
largest posterior construction premium earns 2.0\% per year more than
the average factor (\(t=7.2\)), and the portfolio of the factors with
the smallest posterior construction premium earns 1.1\% per year less
(\(t=-4.9\)). We call the portfolio that buys the first and sells the
second the \emph{long-short construction portfolio}. The long-short
construction portfolio earns 3.1\% per year (\(t=6.3\)), with a Sharpe
ratio of 1.56. Relative to the five factors of Fama and French (2015),
the long-short construction portfolio earns 3.2\% per year (\(t=5.8\)).
The construction premium is thus systematic: within the same
characteristic, the choices that earned more in the past keep earning
more in the following month.

\begin{figure}[htbp]

\centering{

\includegraphics[width=0.9\linewidth,height=\textheight,keepaspectratio]{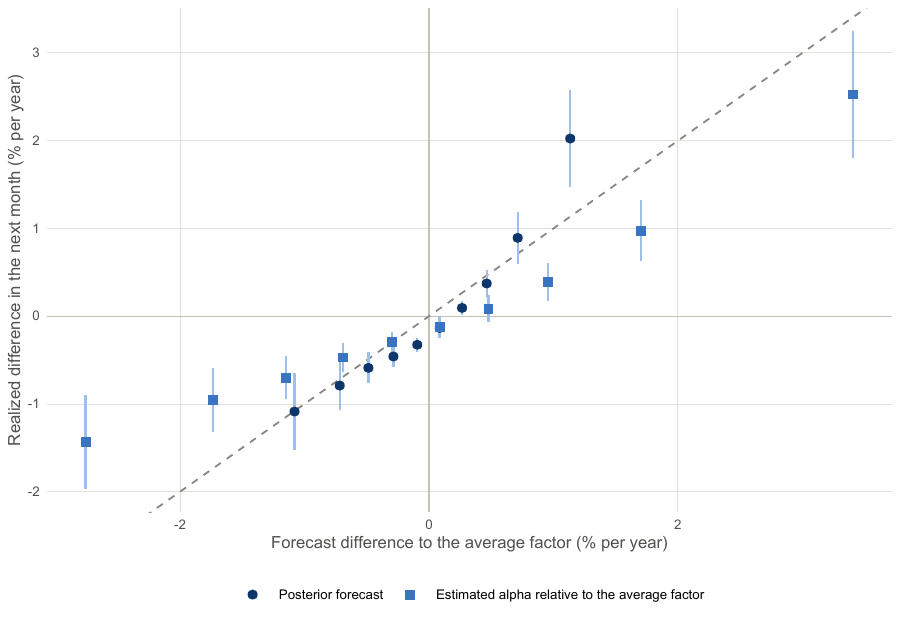}

}

\caption{\label{fig-calibration}\textbf{Forecast and realized differences to the average factor.}\newline  Every
month from December 1993 to November 2025, we sort the factors of every
characteristic into ten groups by the forecast of their difference to
the average factor of the characteristic and hold the groups over the
next month. Dark blue dots (\textcolor[HTML]{0D366B}{$\bullet$}) sort on
the posterior forecast, the posterior construction premium of a factor
relative to the average factor. Blue squares
(\textcolor[HTML]{3A74C0}{\scriptsize$\blacksquare$}) sort on the
estimated alpha of the factor relative to the average factor, up to the
formation date. Each point shows the average forecast of a group and the
average difference that the group earns in the following month, both in
\% per year, averaged over the characteristics and the 384 months from
January 1994 to December 2025. Bars show 95\% confidence intervals from
Newey--West standard errors with 12 lags. The dashed 45-degree line
marks where the forecast equals the realized difference.}

\end{figure}%

The posterior also forecasts how much more a factor earns. The posterior
forecast of a factor is its posterior construction premium relative to
the average factor, the same quantity by which Table~\ref{tbl-sorts}
sorts the factors. Figure~\ref{fig-calibration} compares, for each of
the ten groups of Table~\ref{tbl-sorts}, the average forecast with the
difference to the average factor that the group earns in the following
month. A group whose average forecast equals the difference it earns in
the following month lies on the 45-degree line. The ten groups sorted on
the posterior forecast lie close to this line. Across the factors of a
characteristic, a regression of the realized on the forecast difference
has an average slope of 1.23, which does not differ significantly from
one (\(t=1.2\)).

We also forecast with the estimated alpha of each factor relative to the
average factor, both estimated on the months up to the formation date.
Out of sample, the slope is 0.58 (\(t=-4.8\) against one). The estimated
alphas spread the factors far wider than the later returns do, because
of estimation error, and the posterior shrinks the forecasts to the size
of the later returns.

\emph{Characteristics with a high posterior characteristic alpha also
keep earning more.} Table~\ref{tbl-characteristic-sorts} in Appendix
\ref{sec-characteristic-sorts} sorts the characteristics into ten
portfolios by their posterior characteristic alpha. Buying the portfolio
of the characteristics with the highest and selling the portfolio of
those with the lowest posterior characteristic alpha earns 3.8\% per
year (\(t=2.3\)).

\subsection{The construction premium and trading costs}\label{sec-costs}

Section~\ref{sec-out-of-sample} shows that the construction premium
persists out of sample. This subsection measures how much of the
construction premium an investor keeps after trading costs, and why. We
add trading costs to the out-of-sample portfolios of
Section~\ref{sec-out-of-sample}, which we form every month with the
posterior estimated on the data up to that month. CRSP reports closing
bid and ask quotes for the stocks of all exchanges only from 1993 on
(Abdi and Ranaldo 2017), so the first holding month of
Section~\ref{sec-out-of-sample}, January 1994, is the first month with
trading costs. We split the construction premium into the premium of the
holding choices and the premium of the timing choices. The holding
choices, such as the weighting and the size filter, decide which stocks
a factor holds and with what weight. The timing choices, the lag of the
characteristic and the rebalancing frequency, keep the characteristic up
to date.

For every factor and month, we reconstruct the positions of the long and
the short portfolio and measure three features that drive trading costs.
The first is turnover: half the sum of the absolute differences between
the new weights and the weights to which the positions have drifted over
the month, summed over the long and the short portfolio. A stock that
leaves a portfolio, through the sort or through a delisting, is sold at
its drifted weight, and a stock that enters is bought from zero. The
second is the share of microcaps in the weight of the long and of the
short portfolio, averaged over the two. Microcaps are the stocks whose
market capitalization at the end of the previous month lies below the
20th percentile of the NYSE stocks in the same month. The third is the
cost of the trades. Every trade pays half the quoted spread of its
stock, the closing ask minus the closing bid relative to the midquote,
averaged over the trading days of the month before (Chung and Zhang
2014). Factors on annual specifications keep their stocks for twelve
months but reset the weights every month, and the costs include these
trades. As in Table~\ref{tbl-sorts}, every factor is scaled to a
residual volatility of 10\% per year, and the costs of the factor scale
with the factor. A net return is the scaled return of a factor minus its
scaled cost. A net alpha falls in proportion to the cost, so every
difference in alpha has a break-even cost: the share of the quoted
half-spread at which the difference after costs is zero. As in
Section~\ref{sec-out-of-sample}, the sample runs from January 1994 to
December 2025, 384 months. Table~\ref{tbl-construction-costs} reports
the share of microcaps, the turnover, and the CAPM alpha before and
after costs of the construction portfolios, and the break-even cost of
their differences, again with Newey--West \(t\)-statistics with 12 lags.

\begin{table}

\caption{\label{tbl-construction-costs}\textbf{The construction premium before and after trading costs.}\newline  Panel
A holds the construction portfolios of Table~\ref{tbl-sorts}, which sort
the factors of every characteristic by their posterior construction
premium. Panel B compares, within every characteristic, the factors with
the best and with the worst combination of the choices of one kind, each
averaged over all choices of the other kind. The timing choices are the
lag of the characteristic and the rebalancing frequency; the holding
choices are all other choices, which decide which stocks a factor holds
and with what weight. The rows by persistence split the comparison of
the timing choices every month into three groups of characteristics by
persistence, the rank correlation across stocks between the value of a
stale timing choice and the up-to-date value, averaged over the stale
choices and the months up to the formation date. Low minus high is the
difference of the two outer groups. As in Table~\ref{tbl-sorts}, the
sample runs from January 1994, the first month with quoted spreads, to
December 2025. Microcaps is the share of the weight of the factors in
stocks below the 20th percentile of NYSE market capitalization. Turnover
is in multiples of the value of the factors per year. Both are averages
over the factors of a portfolio and stay empty for differences of
portfolios. The next two columns report the CAPM alpha before costs and
net of the quoted half-spread of every trade, in \% per year, and
Newey--West \(t\)-statistics with 12 lags in parentheses. In both
columns, returns are relative to the return before costs of the average
factor of the characteristic, averaged over the characteristics. The net
alpha of a portfolio thus equals its alpha before costs minus its
trading cost. The break-even cost of a high-minus-low or
best-minus-worst portfolio is the share of the quoted half-spread at
which its net CAPM alpha is zero. Its delta-method standard error, from
the joint Newey--West covariance of the two alphas, is in percentage
points in brackets.}

\centering{

\small
\setlength{\tabcolsep}{3pt}
\begin{tabular*}{\textwidth}{@{\extracolsep{\fill}}lrrrrr}
\toprule
 & & & \multicolumn{2}{c}{CAPM alpha (\% per year)} & \\
\cmidrule(lr){4-5}
Portfolio & Microcaps & Turnover & Before costs & Net of costs & Break-even \\
\midrule
\multicolumn{6}{@{}l}{\textit{Panel A: Factors sorted on their construction choices, minus the average factor}} \\
1 (lowest) & 4\% & 2.5 & −1.3 (−5.9) & −3.0 (−5.0) &  \\
2 & 6\% & 2.7 & −0.9 (−6.6) & −3.0 (−4.9) &  \\
3 & 7\% & 3.0 & −0.7 (−7.2) & −3.1 (−4.8) &  \\
4 & 9\% & 3.3 & −0.5 (−8.5) & −3.3 (−4.8) &  \\
5 & 10\% & 3.7 & −0.4 (−9.4) & −3.7 (−4.7) &  \\
6 & 12\% & 3.9 & −0.1 (−4.8) & −3.8 (−4.5) &  \\
7 & 14\% & 4.0 & 0.2 (3.6) & −4.0 (−4.4) &  \\
8 & 17\% & 4.1 & 0.5 (5.8) & −4.0 (−4.3) &  \\
9 & 20\% & 4.3 & 1.0 (7.0) & −4.0 (−4.2) &  \\
10 (highest) & 26\% & 5.2 & 2.2 (8.0) & −4.7 (−3.9) &  \\
\addlinespace
High minus low &  &  & 3.5 (7.2) & −1.6 (−2.4) & 68\% [8] \\
\addlinespace
\multicolumn{6}{@{}l}{\textit{Panel B: The best and the worst choices of one kind}} \\
\multicolumn{6}{@{}l}{Holding choices} \\
\quad Worst & 3\% & 3.3 & −1.2 (−4.8) & −2.9 (−5.3) &  \\
\quad Best & 39\% & 3.9 & 2.0 (7.7) & −6.9 (−4.0) &  \\
\quad Best minus worst &  &  & 3.3 (6.8) & −4.0 (−3.2) & 45\% [8] \\
\addlinespace
\multicolumn{6}{@{}l}{Timing choices} \\
\quad Worst & 13\% & 2.6 & −1.0 (−3.1) & −3.7 (−4.3) &  \\
\quad Best & 13\% & 5.4 & 1.2 (5.5) & −3.8 (−4.0) &  \\
\quad Best minus worst &  &  & 2.2 (4.2) & −0.1 (−0.4) & 94\% [16] \\
\multicolumn{6}{@{}l}{\quad Best minus worst by persistence} \\
\qquad Low &  &  & 3.9 (4.5) & −2.3 (−2.4) & 63\% [11] \\
\qquad Middle &  &  & 1.9 (3.2) & 1.4 (2.6) & 351\% [78] \\
\qquad High &  &  & 0.8 (3.2) & 0.6 (2.5) & 393\% [117] \\
\qquad Low minus high &  &  & 3.1 (4.2) & −2.9 (−2.9) &  \\
\bottomrule
\end{tabular*}

}

\end{table}%

Panel A shows that \emph{the factors with the largest construction
premium hold more microcaps and trade more}. The portfolio of the
factors with the largest posterior construction premium holds 26\% of
its weight in microcaps and turns over 5.2 times its value a year. The
portfolio of the factors with the smallest posterior construction
premium holds 4\% in microcaps and turns over 2.5 times a year, less
than half as often. Before costs, the long-short construction portfolio
earns a CAPM alpha of 3.5\% per year (\(t=7.2\)). Net of the quoted
half-spread, the long-short construction portfolio earns −1.6\% per year
(\(t=-2.4\)). Trading costs at the quoted half-spread more than absorb
the construction premium: the long-short construction portfolio breaks
even at 68\% of the quoted half-spread, with a standard error of 8
percentage points.

\emph{The construction premium and its trading cost fell together.}
Before costs, the long-short construction portfolio earns 6.3\% per year
from 1994 to 2003, 1.7\% from 2004 to 2013, and 1.6\% from 2014 to 2025.
The Sharpe ratio of the long-short construction portfolio before costs
falls from 2.22 to 1.28. Net of the quoted half-spread, the long-short
construction portfolio earns −6.5\%, −0.2\%, and 0.2\% per year in the
same periods. The costs take far more than the premium in the first
period and about all of the premium in the two later periods. Like the
anomaly returns that Chen and Velikov (2023) study, the construction
premium net of spreads is close to zero from the early 2000s on.

Panel B of Table~\ref{tbl-construction-costs} shows that \emph{trading
costs absorb the premium of both the holding and the timing choices on
average, for different reasons}. For every characteristic and month, we
compare the factors with the best and with the worst combination of the
holding choices, ranked by their posterior construction premium at the
formation date, as in Panel A. Each side averages over all timing
choices. In the same way, we compare the factors with the best and with
the worst combination of the timing choices, each side averaged over all
holding choices. The factors with the best holding choices put 39\% of
their weight in microcaps, against 3\% for the worst, and trade about as
much, 3.9 against 3.3 times their value a year. The best holding choices
earn 3.3\% per year more than the worst before costs (\(t=6.8\)) but
4.0\% per year less after costs (\(t=-3.2\)). The difference breaks even
at 45\% of the quoted half-spread (standard error 8 percentage points).
The factors with the best timing choices put about the same share of
their weight in microcaps as the worst, 13\%, but trade more, 5.4
against 2.6 times their value a year. The best timing choices earn 2.2\%
per year more than the worst before costs (\(t=4.2\)) but 0.1\% per year
less after costs (\(t=-0.4\)). This difference breaks even at 94\% of
the quoted half-spread (standard error 16 percentage points), not
significantly below the quoted half-spread. The holding choices thus
lose their premium at a cost 49 percentage points of the quoted
half-spread lower than the timing choices (\(t=-2.73\)).

\emph{The timing premium survives costs, except for characteristics that
change fast.} The rows by persistence in Panel B of
Table~\ref{tbl-construction-costs} show this result. We measure how fast
a characteristic changes by its persistence: the rank correlation across
stocks between the value that a stale timing choice uses and the
up-to-date value, which a one-month lag with monthly rebalancing uses.
Every month, we average the persistence of a characteristic over its
stale timing choices and over the months up to the formation date, and
split the characteristics into three groups. For the characteristics
with the lowest persistence, the best timing choices earn 3.9\% per year
more than the worst before costs (\(t=4.5\)), but their extra trades
cost 6.2\% per year. After costs, the best timing choices earn 2.3\% per
year less (\(t=-2.4\)) and break even at 63\% of the quoted half-spread.
For the characteristics with the highest persistence, the best timing
choices earn only 0.8\% per year more before costs, and their extra
trades cost 0.2\% per year. After costs, the best timing choices keep
0.6\% per year (\(t=2.5\)). The middle group keeps the most, 1.4\% per
year after costs (\(t=2.6\)), because its timing choices earn 1.9\% per
year before costs, more than those of the slowest group, and cost only
0.5\% per year, far less than those of the fastest group. The timing
choices of the middle and the slowest group break even at 351\% and
393\% of the quoted half-spread, both more than two standard errors
above it. These timing choices thus keep a positive alpha even if trades
cost three times the quoted half-spread. After costs, the group with the
lowest persistence earns 2.9\% per year less than the group with the
highest (\(t=-2.9\)). The group with the lowest persistence carries 89\%
of the extra cost of all groups. The break-even cost of the timing
choices as a whole therefore mostly reflects the costs of fast
characteristics. Novy-Marx and Velikov (2016) find that anomalies with
high turnover do not survive trading costs. Within one characteristic,
the timing choices that keep a fast characteristic up to date trade
more, and the extra trades cost more than the premium they
add.\footnote{If a factor on a stale specification keeps the share
  \(\rho\) of the premium \(P\) of the factors on up-to-date
  specifications, the factor earns \((1-\rho)P\) less than these
  factors. Every month, a regression across characteristics of the
  return of every stale combination of timing choices minus that of the
  factors on up-to-date specifications on \(-(1-\rho)P\), with a fixed
  effect for every combination, gives an average slope of 0.75
  (\(t=4.4\)). Next to the posterior forecast of the same returns, the
  difference between the posterior construction premium of the stale and
  of the up-to-date timing choices, the slope falls to 0.47 (\(t=2.9\)),
  and the slope on the posterior forecast is 0.90 (\(t=4.2\)).
  Persistence thus adds to the posterior forecast.} Book-to-market
changes slowly, so a one-month lag earns only 0.05\% per year more than
Fama--French timing for book-to-market, against 0.54\% per year for
momentum over the past 12 months. The gain from an up-to-date price that
Asness and Frazzini (2013) find for the book-to-market factor comes from
the correlation of the up-to-date price with momentum, which the alpha
of a single factor against the market does not show.

The quoted half-spread overstates the costs of large institutional
investors and understates those of typical mutual funds. The trading
costs of a large institutional investor are less than a tenth as large
as earlier studies suggest (Frazzini et al. 2012), but this investor
does not trade microcaps (Frazzini et al. 2018), in which the best
holding choices put 39\% of their weight. The all-in costs of mutual
funds exceed the costs that bid-ask spreads alone imply (Patton and
Weller 2020). Neither investor thus keeps the premium of the holding
choices: the investor whose costs are low enough does not hold the
microcaps in which the premium lies, and the investor who holds them
pays more than the quoted half-spread.

Part of the premium of the holding choices may be a bias rather than a
return. Noise in observed prices, such as the bid-ask bounce, raises the
average return of equal-weighted portfolios of illiquid stocks
(Asparouhova et al. 2010, 2013). The factors reset their weights every
month, so the bias affects the equal-weighted factors, and more so the
more microcaps they hold. Such a bias would make the premium of the
holding choices before costs smaller than
Table~\ref{tbl-construction-costs} reports, and the costs would absorb
an even larger share of it.

Section~\ref{sec-theory} explains why trading costs absorb the premium
of both the holding and the timing choices. The holding choices tilt the
weights toward small stocks, whose expected returns differ more between
the long and the short portfolio, so the weights pick up more beyond the
characteristic. The same small stocks are expensive to trade, and the
costs take more than the tilt earns. The timing choices let the factor
capture more of the premium of the characteristic, but an up-to-date
characteristic needs more trades, and for characteristics that change
fast, the costs of these trades take more than the up-to-date
characteristic adds. Hou et al. (2020) find that microcaps drive many
anomalies, and Novy-Marx and Velikov (2016) and Chen and Velikov (2023)
find that trading costs absorb most anomaly returns. Our split shows
that the costs fall on both parts of the construction premium: the
holding choices pay through expensive stocks, the timing choices through
more trades.

\section{Conclusion}\label{sec-conclusion}

A portfolio sort constructs a factor from a characteristic, and the
construction is not neutral. The alpha of a portfolio sort contains the
premium of the characteristic, the construction premium, and estimation
error, and the construction choices move the latter two. Our model
attributes most of the differences between the factors of a
characteristic to estimation error, so the estimated alpha of a single
factor overstates the difference that its construction makes. The
differences that remain are systematic: the choices that earned more in
the past keep earning more out of sample. Trading costs absorb these
differences. Before costs, from January 1994, the factors with the
largest posterior construction premium earn a CAPM alpha of 3.5\% per
year higher than the factors with the smallest. Net of costs at the
quoted half-spread, the long-short construction portfolio loses 1.6\%
per year. Trading costs absorb most of the premium of both the holding
and the timing choices. The choices that decide which stocks a factor
holds earn their premium in microcaps and break even at 45\% of the
quoted half-spread. The choices that keep the characteristic up to date
earn their premium by trading more and break even at 94\%, and most of
their costs come from the characteristics that change fast. For the
characteristics that change slowly, the timing choices keep part of
their premium after costs.

For researchers, a single specification is one draw from a menu. The
alpha of a single factor mixes the premium of the characteristic with a
construction premium and with estimation error. The reference factor
carries more construction premium and more estimation error than the
average factor of its characteristic. Reporting the average factor and
the construction premium of each choice, with a correction for
estimation error, shows how much of the alpha of a single factor comes
from the choices on its specification. For investors, the construction
premium pays only if their trades cost less than 68\% of the quoted
half-spread.

The details of a portfolio sort therefore matter, and not only as a
source of noise. The estimated alphas disperse widely across
construction choices, but our model attributes most of the dispersion to
estimation error. The part that remains is systematic: the weighting
scheme, the size filter, and the timing of the characteristic move the
alphas of most characteristics in the same direction, in sample and out
of sample. Non-standard errors are thus not only large but matter: the
construction a researcher chooses shifts the alpha of the factor in a
predictable direction, and this construction premium is a premium that
asset pricing has to explain and that an investor pays for in trading
costs.

\newpage

\section*{References}\label{references}
\addcontentsline{toc}{section}{References}

\begingroup
\singlespacing

\protect\phantomsection\label{refs}

\endgroup

\newpage

\section*{Appendix}\label{appendix}
\addcontentsline{toc}{section}{Appendix}

\appendix
\setcounter{figure}{0}
\setcounter{table}{0}
\renewcommand{\thefigure}{A\arabic{figure}}
\renewcommand{\thetable}{A\arabic{table}}

\section{The model in matrix form and proofs}\label{sec-proofs}

\textbf{Complete pooling.} Stacking the \(P\) estimated alphas of
characteristic \(f\) gives \(\hat\alpha_f=\iota\alpha_f+\xi_f\), where
the estimation error \(\xi_f\) is normal with covariance matrix
\(\Sigma_\xi\) and the prior is \(\alpha_f\sim N(0,\tau^2)\). The
posterior density of \(\alpha_f\) is proportional to \[
\exp\left(-\frac{\alpha_f^2}{2\tau^2}
-\frac{1}{2}\left(\hat\alpha_f-\iota\alpha_f\right)'\Sigma_\xi^{-1}
\left(\hat\alpha_f-\iota\alpha_f\right)\right).
\] Collecting the terms in \(\alpha_f\) shows that the posterior is
normal with precision \(1/\tau^2+\iota'\Sigma_\xi^{-1}\iota\) and mean
\(\iota'\Sigma_\xi^{-1}\hat\alpha_f/(1/\tau^2+\iota'\Sigma_\xi^{-1}\iota)\).
Writing \(\sigma_\lambda^2=1/(\iota'\Sigma_\xi^{-1}\iota)\) for the
variance of the estimation error of the weighted average
\(\lambda'\hat\alpha_f\), with
\(\lambda=\Sigma_\xi^{-1}\iota/(\iota'\Sigma_\xi^{-1}\iota)\), gives the
posterior mean \(\kappa\,\lambda'\hat\alpha_f\) and the posterior
variance \(\kappa\sigma_\lambda^2\), with
\(\kappa=1/(1+\sigma_\lambda^2/\tau^2)\).

With residuals of equal volatility \(\sigma\) and equal correlation
\(\rho\), the estimation errors have covariance matrix
\(\Sigma_\xi=\frac{\sigma^2}{T}\left((1-\rho)I_P+\rho\,\iota\iota'\right)\).
Then \(\Sigma_\xi\iota=\frac{\sigma^2}{T}(1+(P-1)\rho)\iota\), so
\(\Sigma_\xi^{-1}\iota=\iota\,T/(\sigma^2(1+(P-1)\rho))\). All weights
equal \(1/P\), the weighted average is the simple average, and
\(\sigma_\lambda^2=\frac{\sigma^2}{T}\,\frac{1+(P-1)\rho}{P}=\frac{\sigma^2}{T}\phi\),
as in Equation (\ref{eq-pooledposterior}).

\textbf{The model in matrix form.} Decision \(d\) offers \(C_d\)
choices, and all decisions together offer \(C=\sum_{d=1}^{D}C_d\)
choices. In vector form, the model is
\begin{equation}\protect\phantomsection\label{eq-vector}{
\alpha=Z\left(Ma+s\right)+X\delta+\tilde X\eta+\nu,
}\end{equation} where \(\alpha\) and \(\nu\) stack the \(KP\) factor
alphas and idiosyncratic alphas, \(a\) stacks the \(J\) theme alphas,
\(s\) stacks the \(K\) characteristic-specific alphas, \(\delta\) stacks
the common construction premium of each of the \(C\) choices, and
\(\eta\) stacks the characteristic-specific construction premium of each
of the \(KC\) pairs of a characteristic and a choice. Each row of the
matrices \(Z\), \(X\), and \(\tilde X\) belongs to one factor. We order
the factors by characteristic and, within a characteristic, by
specification, so that row \((f,p)\) belongs to characteristic \(f\)
constructed with specification \(p\). The \(KP\times K\) matrix \(Z\)
records the characteristic of each factor: row \((f,p)\) has a one in
column \(f\) and zeros in all other columns. The \(K\times J\) matrix
\(M\) records the theme of each characteristic in the same way. The
\(KP\times C\) matrix \(X\) records the choices of each factor: row
\((f,p)\) has a one in the column of each of the \(D\) choices on
specification \(p\) and zeros in the other \(C-D\) columns. The
\(KP\times KC\) matrix \(\tilde X\) does the same for the
characteristic-specific construction premium: row \((f,p)\) has ones
only in the \(D\) columns that belong to characteristic \(f\) and the
choices on specification \(p\).

The constraint that the construction premium sums to zero at every
decision enters through the prior. The vector \(\delta_d\) of the common
construction premium of the choices at decision \(d\) has covariance
matrix \(\psi^2H_d\), where \(H_d=I_{C_d}-\iota\iota'/C_d\) and
\(\iota\) is a \(C_d\times1\) vector of ones. A vector with this
covariance matrix arises from independent normal draws with variance
\(\psi^2\) after subtracting the mean of the draws over the choices at
the decision, so the vector sums to zero. The \(C\times C\) matrix \(H\)
is block diagonal with blocks \(H_1,\ldots,H_D\). The
characteristic-specific construction premium of the choices of each
characteristic has the \(C\times C\) covariance matrix \(\Psi_s\), block
diagonal with blocks \(\psi_{s,1}^2H_1,\ldots,\psi_{s,D}^2H_D\). The
prior covariance matrix of the factor alphas is then
\begin{equation}\protect\phantomsection\label{eq-omega}{
\Omega=\operatorname{Var}(\alpha)
=Z\left(MM'\tau_a^2+I_K\tau_s^2\right)Z'
+XHX'\psi^2+\tilde X\left(I_K\otimes\Psi_s\right)\tilde X'
+I_{KP}\,\sigma_\nu^2.
}\end{equation} In matrix form, the characteristic alphas are
\(\alpha^{\mathrm{characteristic}}=Ma+s\), with
\(\operatorname{Var}(\alpha^{\mathrm{characteristic}})=MM'\tau_a^2+I_K\tau_s^2\),
\(\operatorname{Cov}(\alpha^{\mathrm{characteristic}},\hat\alpha)=(MM'\tau_a^2+I_K\tau_s^2)Z'\),
\(\operatorname{Var}(\delta)=\psi^2H\), and
\(\operatorname{Cov}(\delta,\hat\alpha)=\psi^2HX'\). The posterior means
in Equation (\ref{eq-partsmean}) are then
\begin{equation}\protect\phantomsection\label{eq-postparts}{
\begin{aligned}
E\left(\alpha^{\mathrm{characteristic}}\mid\hat\alpha\right)
&=\left(MM'\tau_a^2+I_K\tau_s^2\right)Z'\left(\Omega+\Sigma_\xi\right)^{-1}\hat\alpha,\\
E\left(\delta\mid\hat\alpha\right)
&=\psi^2HX'\left(\Omega+\Sigma_\xi\right)^{-1}\hat\alpha.
\end{aligned}
}\end{equation}

\textbf{Proof of Proposition~\ref{prp-posterior}.} The prior is
\(\alpha\sim N(0,\Omega)\), and the estimation error
\(\hat\alpha-\alpha\sim N(0,\Sigma_\xi)\) is independent of \(\alpha\).
The posterior density of \(\alpha\) is therefore proportional to \[
\exp\left(-\frac{1}{2}\alpha'\Omega^{-1}\alpha
-\frac{1}{2}\left(\hat\alpha-\alpha\right)'\Sigma_\xi^{-1}
\left(\hat\alpha-\alpha\right)\right).
\] Collecting the terms in \(\alpha\) shows that the posterior is normal
with mean
\(\left(\Omega^{-1}+\Sigma_\xi^{-1}\right)^{-1}\Sigma_\xi^{-1}\hat\alpha\),
which is Equation (\ref{eq-postmean}), and variance
\begin{equation}\protect\phantomsection\label{eq-postvar}{
\operatorname{Var}\left(\alpha\mid\hat\alpha\right)
=\left(\Omega^{-1}+\Sigma_\xi^{-1}\right)^{-1},
}\end{equation} as in Proposition 4 of JKP. The matrix \(\Omega\) is
invertible because the idiosyncratic alphas add \(\sigma_\nu^2\) to its
diagonal.

\textbf{Proof of Proposition~\ref{prp-parts}.} The characteristic alphas
\(\alpha^{\mathrm{characteristic}}\) and the estimated alphas
\(\hat\alpha\) are jointly normal with mean zero, covariance
\(\operatorname{Cov}(\alpha^{\mathrm{characteristic}},\hat\alpha)\), and
\(\operatorname{Var}(\hat\alpha)=\Omega+\Sigma_\xi\). The conditional
distribution of a normal vector gives the posterior mean of the
characteristic alphas in Equation (\ref{eq-partsmean}) and their
posterior variance. The same argument gives the posterior of the common
construction premium. The posterior variances are
\begin{equation}\protect\phantomsection\label{eq-partsvar}{
\begin{aligned}
\operatorname{Var}\left(\alpha^{\mathrm{characteristic}}\mid\hat\alpha\right)
&=\operatorname{Var}\left(\alpha^{\mathrm{characteristic}}\right)
-\operatorname{Cov}\left(\alpha^{\mathrm{characteristic}},\hat\alpha\right)\left(\Omega+\Sigma_\xi\right)^{-1}\operatorname{Cov}\left(\hat\alpha,\alpha^{\mathrm{characteristic}}\right),\\
\operatorname{Var}\left(\delta\mid\hat\alpha\right)
&=\operatorname{Var}\left(\delta\right)
-\operatorname{Cov}\left(\delta,\hat\alpha\right)\left(\Omega+\Sigma_\xi\right)^{-1}\operatorname{Cov}\left(\hat\alpha,\delta\right).
\end{aligned}
}\end{equation} For the prior covariances, \(\hat\alpha_{g,p}\) contains
\(\alpha_g=a_{j(g)}+s_g\), and the estimation error and the other parts
of the alpha are independent of \(\alpha_f\), so
\(\operatorname{Cov}(\alpha_f,\hat\alpha_{g,p})=\operatorname{Cov}(\alpha_f,\alpha_g)=\tau_a^2\,1\{j(f)=j(g)\}+\tau_s^2\,1\{f=g\}\).
Likewise, \(\hat\alpha_{g,p}\) contains \(\delta_{d,c_d(p)}\) at
decision \(d\), and the common construction premium of the choices at
decision \(d\) has covariance matrix \(\psi^2H_d\), so
\(\operatorname{Cov}(\delta_{d,c},\hat\alpha_{g,p})=\psi^2\left(1\{c_d(p)=c\}-1/C_d\right)\).

\textbf{The construction premium on one characteristic.}
Section~\ref{sec-results} also uses the posterior of the construction
premium of a choice on one characteristic,
\(\gamma_{f,d,c}=\delta_{d,c}+\eta_{f,d,c}\), for the best and the worst
specifications and for the out-of-sample sorts of the factors. The same
argument gives the posterior of the characteristic-specific construction
premium. The estimated alpha \(\hat\alpha_{g,p}\) contains
\(\eta_{g,d,c_d(p)}\) at decision \(d\). The characteristic-specific
construction premium of the choices of one characteristic at decision
\(d\) has covariance matrix \(\psi_{s,d}^2H_d\) and is independent
across characteristics, so
\(\operatorname{Cov}(\eta_{f,d,c},\hat\alpha_{g,p})=\psi_{s,d}^2\left(1\{c_d(p)=c\}-1/C_d\right)1\{f=g\}\).
The posterior of \(\gamma_{f,d,c}\) adds the two parts, with the prior
covariance
\(\operatorname{Cov}(\gamma_{f,d,c},\hat\alpha_{g,p})=\left(\psi^2+\psi_{s,d}^2\,1\{f=g\}\right)\left(1\{c_d(p)=c\}-1/C_d\right)\).

\section{Empirical Bayes estimation}\label{sec-eb}

The posteriors in Proposition~\ref{prp-posterior} and
Proposition~\ref{prp-parts} require the prior variances \(\tau_a^2\),
\(\tau_s^2\), \(\psi^2\), \(\psi_{s,1}^2,\ldots,\psi_{s,D}^2\), and
\(\sigma_\nu^2\). We learn the prior variances from the data by
empirical Bayes, as JKP do. If characteristic alphas differ a lot, the
estimated characteristic alphas differ more than estimation error alone
can explain. The excess dispersion across themes measures \(\tau_a^2\),
and the excess dispersion across the characteristics within a theme
measures \(\tau_s^2\). In the same way, the dispersion of the
construction premium across choices measures \(\psi^2\), the dispersion
of the construction premium of a choice across characteristics measures
\(\psi_{s,d}^2\) decision by decision, and the dispersion left in the
factor alphas measures \(\sigma_\nu^2\). Given the hyperparameters
\(\theta=(\tau_a,\tau_s,\psi,\psi_{s,1},\ldots,\psi_{s,D},\sigma_\nu)\),
the prior mean of the factor alphas is zero and their prior covariance
matrix is \(\Omega(\theta)\).

The estimated alphas add the estimation errors to the alphas,
\(\hat\alpha=\alpha+\xi\). Both parts are normal with mean zero and
independent of each other, so the estimated alphas are normal with mean
zero and the sum of the two covariance matrices,
\begin{equation}\protect\phantomsection\label{eq-marginal}{
\hat\alpha\sim N\left(0,\ \Omega(\theta)+\Sigma_\xi\right).
}\end{equation} This distribution no longer depends on the unknown alpha
components, only on the hyperparameters. Read as a function of
\(\theta\), this distribution is the likelihood of the hyperparameters.
We plug in an estimate \(\hat\Sigma_\xi\) of the covariance matrix of
the estimation errors and set \(\theta\) to the values that maximize the
likelihood in Equation (\ref{eq-marginal}). Given these values,
Proposition~\ref{prp-posterior} and Proposition~\ref{prp-parts} deliver
the posteriors of the factor alphas, the characteristic alphas, and the
common construction premium in closed form. Empirical Bayes thus sets
the hyperparameters to their most likely values instead of integrating
over them. With 3,916,800 factors, \(\hat\Sigma_\xi\) needs structure.
Appendix \ref{sec-estimation} describes the estimate of
\(\hat\Sigma_\xi\) and the computation.

\section{Estimation details}\label{sec-estimation}

\textbf{From factors to portfolios of factors.} The 3,916,800 factors
cannot enter Equation (\ref{eq-marginal}) directly. The full menu helps.
For each characteristic, we replace the \(P\) factors with the average
factor and \(P-1\) long--short portfolios of factors, without losing
information. The first portfolio is the average factor. For each
decision \(d\), \(C_d-1\) portfolios are spreads between the factors
with one choice and the average factor. The last spread adds nothing,
because the \(C_d\) spreads sum to zero. The interaction spreads, which
compare combinations of choices at two or more decisions, make up the
rest. The model splits along these portfolios. The alpha of the average
factor of characteristic \(f\) is \(\alpha_f\) plus an average of
idiosyncratic alphas. The alpha of the spread of choice \(c\) at
decision \(d\) is the construction premium
\(\gamma_{f,d,c}=\delta_{d,c}+\eta_{f,d,c}\) plus an average of
idiosyncratic alphas. The alphas of the interaction spreads contain only
idiosyncratic alphas.

\textbf{Covariance of the estimation errors.} We estimate the covariance
of the estimation errors of these portfolios from their monthly
residuals, divided by the number of months. The panel is balanced: every
factor has returns in the same 786 months. We treat the estimation
errors of the average factors, of the spreads at each decision, and of
the interaction spreads as uncorrelated with each other. Within a
characteristic, the spreads at one decision have a full covariance
matrix. Across characteristics, we follow JKP and impose a block
equicorrelation structure with the themes of Section~\ref{sec-data} as
blocks. The correlation between the portfolios of two characteristics is
the average correlation over all pairs of characteristics in the same
two themes. For the spreads at a decision, we first standardize the
spreads of each characteristic by their covariance matrix. The
correlation then does not depend on which \(C_d-1\) spreads we choose.
For the interaction spreads, we pool the variance over the spreads of
the same decisions. We treat these spreads as uncorrelated with each
other and across characteristics.

\textbf{Likelihood.} With these assumptions, the likelihood in Equation
(\ref{eq-marginal}) splits into one part for the average factors, one
part for the spreads at each decision, and one part for the interaction
spreads. The first part has 170 dimensions, and the part for decision
\(d\) has \(170\,(C_d-1)\). The parts share only the hyperparameters.
Within the part for the average factors, the theme alphas link the
characteristics, and within the part for a decision, the common
construction premium does. Each part is normal, so we integrate out its
alpha components in closed form. The average factors carry the
information on \(\tau_a^2\) and \(\tau_s^2\), the spreads the
information on \(\psi^2\) and the \(\psi_{s,d}^2\), and all parts the
information on \(\sigma_\nu^2\). We maximize the likelihood over the 15
hyperparameters by coordinate ascent.

\textbf{Out-of-sample estimation.} For Section~\ref{sec-out-of-sample},
we repeat the whole estimation every month from December 1993 to
November 2025, each time on the months from July 1960 up to the
formation date. Every window estimates the hyperparameters anew and
assigns the characteristics without a JKP counterpart to their themes
with the correlations of the window, so the posterior uses no later
information. A characteristic enters a window once each of its factors
has at least 60 months with a nonzero return, because a factor needs
returns to estimate its residual volatility. Within a window, we scale
every factor to a residual volatility of 10\% per year with the months
of the window only.

\section{Specifications, reference specifications, and
themes}\label{sec-library}

\textbf{Specifications.} Every specification follows the portfolio sort
of the \emph{tidyfinance} package (Frey et al. 2026b), version 1.0.0.
The package applies the filters of Table~\ref{tbl-menu}, computes the
breakpoints, and assigns and weights the stocks. With annual
rebalancing, the package applies the filters in July and keeps the
stocks that pass them until the following June.

\textbf{Reference specifications.} The reference specification of a
characteristic follows the documentation and code of Chen and Zimmermann
(2022), as the factor library maps the documented choices onto its grid.
The mapping onto our menu requires a few pragmatic choices. When the
original study uses a number of portfolios or a rebalancing frequency
that the menu does not offer, we take the closest option on the menu,
with closeness measured in ratios: quartiles, for example, map to
quintiles. A characteristic without a documented quantile maps to
quintiles, the default of the code of Chen and Zimmermann (2022). Every
reference specification uses the one-month lag, because Chen and
Zimmermann (2022) date each characteristic at the month in which it
becomes available: six months after the fiscal year end for annual and
three months after the quarter end for quarterly accounting data. Of the
further filters of the original studies, the NYSE size filter and the
minimum stock price of \$5 are on our menu. Every reference
specification keeps financial firms and utilities. The breakpoints come
from NYSE stocks when the original study uses NYSE breakpoints, and from
all exchanges otherwise. Choices that Chen and Zimmermann (2022) leave
open take the option that drops no stocks. For 66 characteristics, the
mapping is exact. For these characteristics, the original study sorts on
one variable, weights equally or by value, goes long and short a
tercile, quintile, or decile, rebalances monthly or annually, and
applies no further filter.

\textbf{Themes.} JKP form their themes by clustering factors on the
correlations of their CAPM residuals and name each theme after the
characteristics that dominate it. For each of the 78 characteristics
that JKP do not study, we compute the average correlation between the
CAPM residuals of its average factor and those of the characteristics
with a JKP counterpart in each theme. We assign the characteristic to
the theme with the highest average correlation. This criterion is the
one behind the clustering of JKP, applied one characteristic at a time.

\section{Additional Tables and Figures}\label{sec-additional}

\subsection{Estimated alphas by characteristic}\label{sec-ridges}

\begin{figure}[htbp]

\centering{

\includegraphics[width=0.88\linewidth,height=\textheight,keepaspectratio]{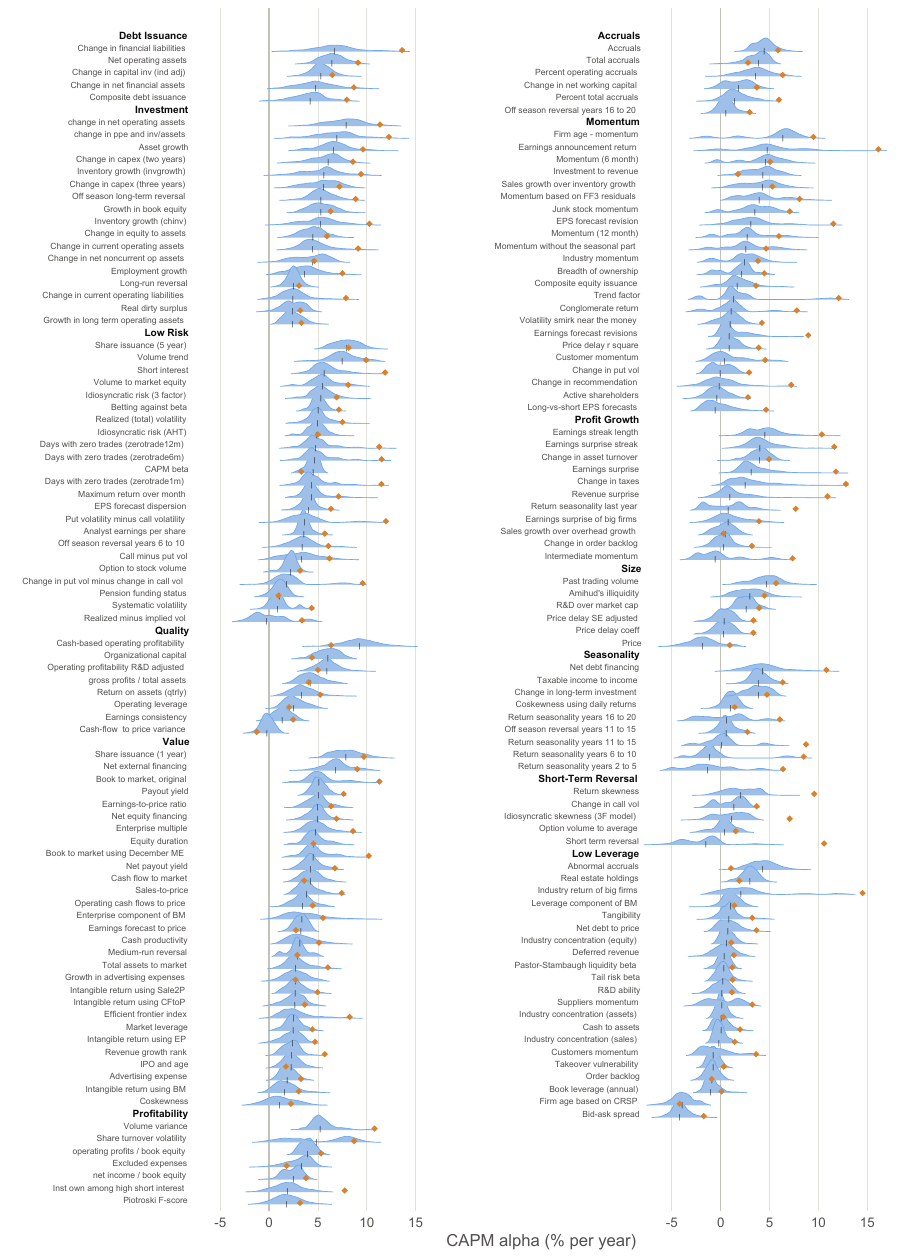}

}

\caption{\label{fig-ridges}\textbf{Estimated alphas across factors, by characteristic.}\newline  Each
light blue ridge shows the distribution of the estimated CAPM alphas, in
\% per year, of all 23,040 factors of one characteristic. Every factor
is scaled to a residual volatility of 10\% per year. Characteristics are
grouped by JKP theme, with the themes in the order of Panel B of
Table~\ref{tbl-alphas}, from the top left to the bottom right. Within a
theme, characteristics are sorted by their median alpha, marked by the
vertical tick. The orange diamond
(\textcolor[HTML]{D9822B}{$\blacklozenge$}) marks the estimated alpha of
the reference factor. All ridges share one density scale. The sample
runs from July 1960 to December 2025.}

\end{figure}

Figure~\ref{fig-ridges} shows the distribution of the estimated alphas
of all factors of every characteristic, which Section~\ref{sec-data}
discusses.

\subsection{The construction premium by
characteristic}\label{sec-characteristic-effects}

\begin{figure}[htbp]

\centering{

\includegraphics[width=0.9\linewidth,height=\textheight,keepaspectratio]{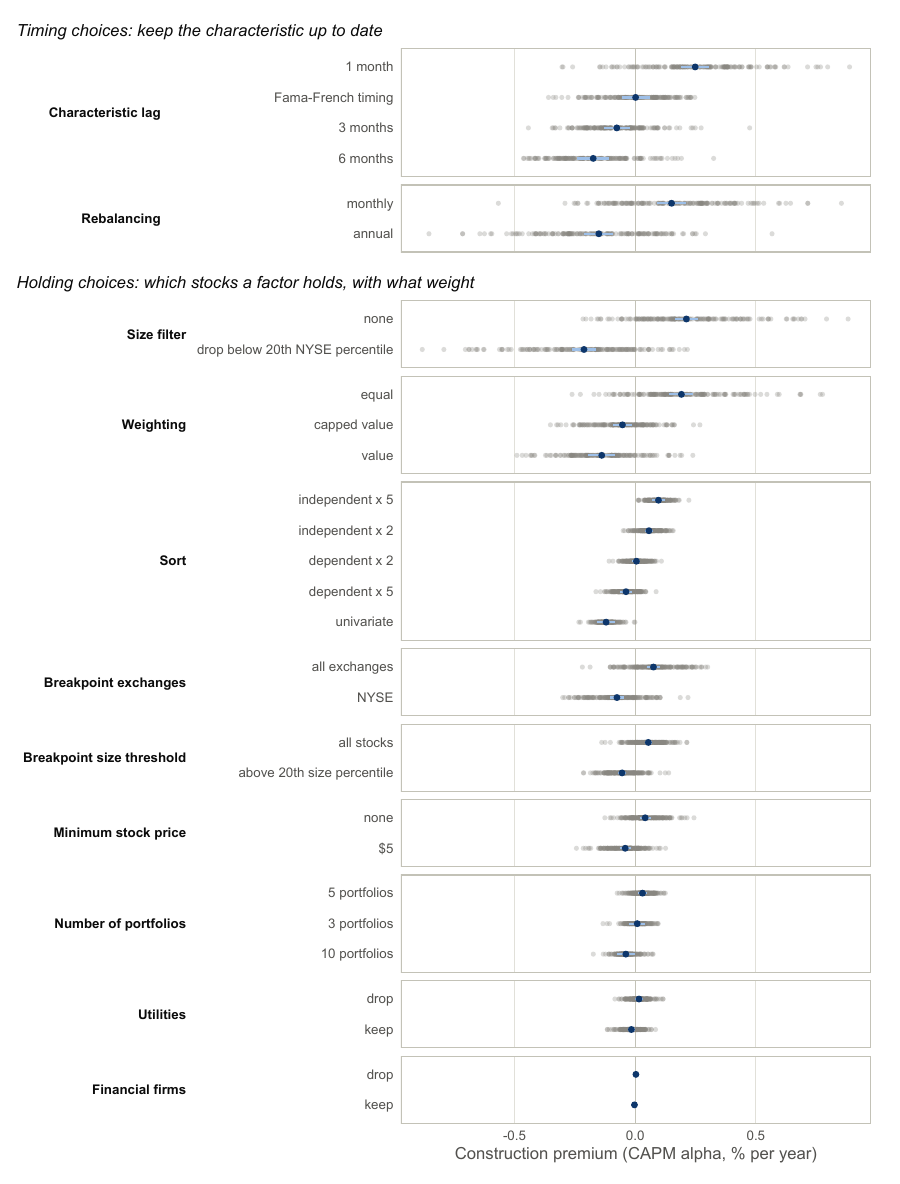}

}

\caption{\label{fig-choice-characteristics}\textbf{The construction premium by characteristic.}\newline  Dark
blue dots (\textcolor[HTML]{0D366B}{$\bullet$}) and bars show the
posterior mean of the common construction premium \(\delta_{d,c}\) of
each choice with its 95\% credible interval. Grey points show the
posterior mean of the construction premium of the choice on each
characteristic, \(\gamma_{f,d,c}=\delta_{d,c}+\eta_{f,d,c}\), the common
plus the characteristic-specific construction premium. As in
Figure~\ref{fig-choices}, the decisions form two blocks, the timing
choices and the holding choices. The construction premium is in \% per
year of CAPM alpha, relative to the average over all choices at the same
decision. The sample runs from July 1960 to December 2025.}

\end{figure}

Figure~\ref{fig-choice-characteristics} repeats Figure~\ref{fig-choices}
and adds the posterior mean of the construction premium of every choice
on every characteristic, the common plus the characteristic-specific
construction premium, \(\gamma_{f,d,c}=\delta_{d,c}+\eta_{f,d,c}\).

\subsection{Out-of-sample sorts on the characteristic
alpha}\label{sec-characteristic-sorts}

Table~\ref{tbl-characteristic-sorts} shows that characteristics with a
high posterior characteristic alpha keep earning more out of sample.
Each month, we sort the characteristics into ten portfolios by their
posterior characteristic alpha. A portfolio holds the average factor of
each of its characteristics, that is, all 23,040 factors of the
characteristic in equal proportions. The portfolio of the
characteristics with the highest posterior characteristic alpha earns a
mean return of 4.8\% per year, and the portfolio of the characteristics
with the lowest 1.0\% per year. Buying the first and selling the second
earns 3.8\% per year (\(t=2.3\)), with a Sharpe ratio of 0.46. This
long-short portfolio has a negative market beta, so the CAPM alpha,
6.1\% per year, exceeds the mean return. Relative to the five factors,
the long-short portfolio earns 3.3\% per year (\(t=2.7\)). The
characteristics with a high posterior characteristic alpha thus keep
earning a premium after the posterior identifies them.

\begin{table}

\caption{\label{tbl-characteristic-sorts}\textbf{Out-of-sample sorts on the posterior characteristic alpha.}\newline  Every
month from December 1993 to November 2025, we estimate the model of
Section~\ref{sec-model} on the months up to that month and sort the 154
to 170 characteristics whose factors all have at least 60 months of
nonzero returns at the formation date into ten portfolios by their
posterior characteristic alpha, which we hold over the next month, from
January 1994 to December 2025. A portfolio holds 15 to 17
characteristics, each through its average factor, in equal proportions.
Every factor is scaled to a residual volatility of 10\% per year, here
with the months up to the formation date only, so the scaling uses no
later information. High minus low is the highest minus the lowest
portfolio. The columns report the annualized mean return, the annualized
Sharpe ratio, and the alphas relative to the CAPM and to the three- and
five-factor models (Fama and French 1993, 2015), in \% per year, with
Newey--West \(t\)-statistics with 12 lags in parentheses.}

\centering{

\small
\begin{tabular*}{\textwidth}{@{\extracolsep{\fill}}lrrrrr}
\toprule
 & & & \multicolumn{3}{c}{Alpha (\% per year)} \\
\cmidrule(l){4-6}
Portfolio & Mean & Sharpe & CAPM & FF3 & FF5 \\
\midrule
1 (lowest) & 1.0 (2.3) & 0.41 & 0.6 (1.2) & 0.8 (2.2) & 1.1 (2.7) \\
2 & 0.7 (1.3) & 0.26 & 0.6 (1.2) & 0.7 (1.5) & 0.6 (1.3) \\
3 & 1.8 (3.2) & 0.64 & 1.9 (3.2) & 1.9 (3.1) & 1.8 (2.9) \\
4 & 1.8 (2.6) & 0.56 & 2.1 (2.5) & 1.8 (3.0) & 0.9 (2.1) \\
5 & 1.9 (2.1) & 0.39 & 3.1 (3.0) & 2.4 (4.3) & 1.0 (2.3) \\
6 & 2.2 (1.8) & 0.37 & 4.2 (3.4) & 3.5 (4.3) & 1.8 (2.5) \\
7 & 1.7 (1.4) & 0.26 & 4.0 (3.4) & 3.2 (4.2) & 1.4 (2.1) \\
8 & 2.1 (1.8) & 0.35 & 4.2 (3.6) & 3.5 (5.0) & 2.0 (2.8) \\
9 & 2.4 (2.3) & 0.48 & 3.8 (3.5) & 3.2 (4.4) & 2.3 (3.6) \\
10 (highest) & 4.8 (3.6) & 0.73 & 6.7 (4.5) & 6.1 (4.8) & 4.4 (4.0) \\
\addlinespace
High minus low & 3.8 (2.3) & 0.46 & 6.1 (3.4) & 5.3 (3.9) & 3.3 (2.7) \\
\bottomrule
\end{tabular*}

}

\end{table}%

\clearpage

\subsection{The model on smaller menus}\label{sec-menus}

We measure the construction premium of a choice against the average over
the choices at the same decision, so the construction premium could
depend on which choices the menu offers. We therefore estimate the model
again on smaller menus. A smaller menu keeps only some of the choices at
one decision, such as only value weights, and all choices at the other
decisions. We estimate the model on every such menu, 70 in all.

\begin{figure}[htbp]

\centering{

\includegraphics[width=0.9\linewidth,height=\textheight,keepaspectratio]{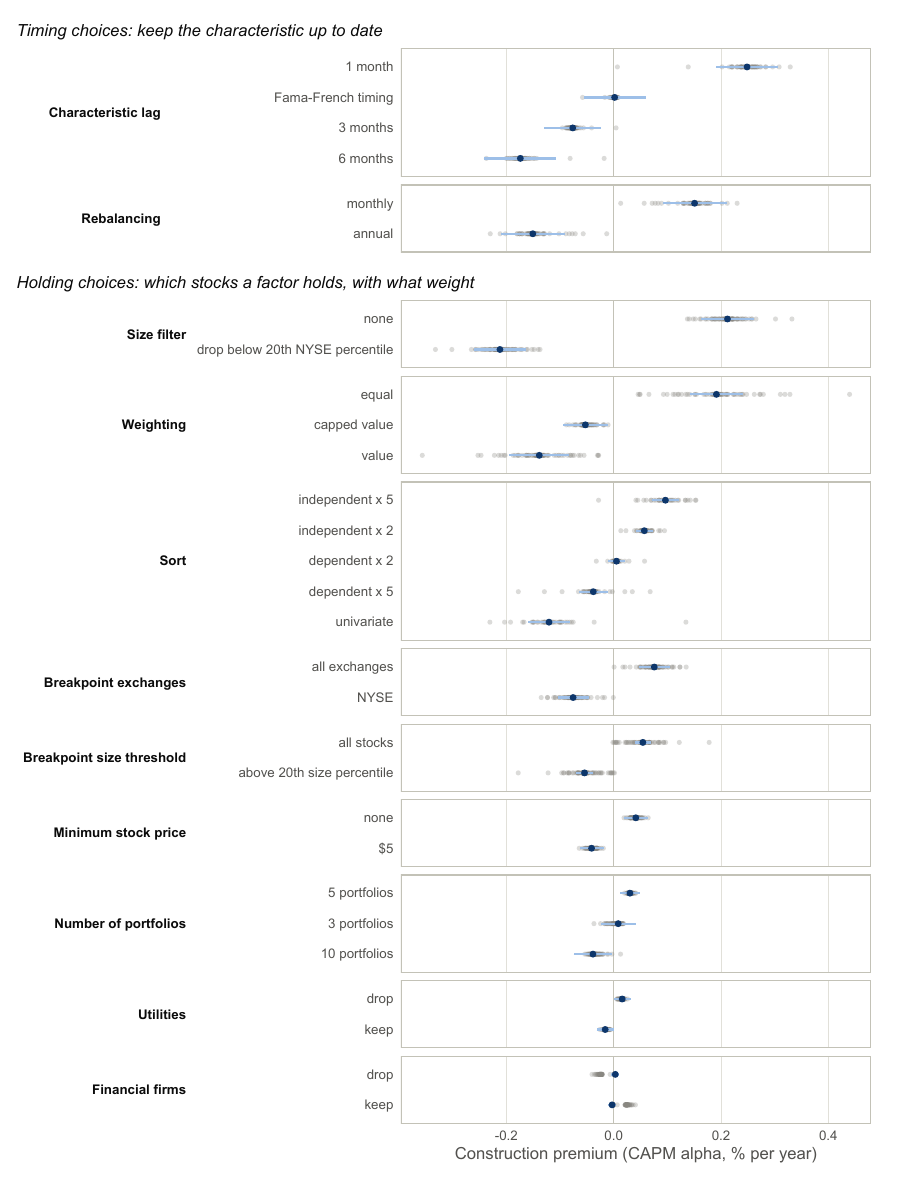}

}

\caption{\label{fig-menus}\textbf{The construction premium on smaller menus.}\newline  Dark
blue dots (\textcolor[HTML]{0D366B}{$\bullet$}) and bars show the
posterior mean of the common construction premium \(\delta_{d,c}\) of
each choice on the full menu, with its 95\% credible interval. Grey
points show the posterior mean of the common construction premium of the
choice on each smaller menu that keeps all choices at the decision of
the choice, 1,760 points in all. Every smaller menu keeps only some of
the choices at one decision and all choices at the other decisions. As
in Figure~\ref{fig-choices}, the decisions form two blocks, the timing
choices and the holding choices. The construction premium is in \% per
year of CAPM alpha, relative to the average over all choices at the same
decision on the same menu. The sample runs from July 1960 to December
2025.}

\end{figure}

Figure~\ref{fig-menus} repeats Figure~\ref{fig-choices} and adds the
posterior mean of the common construction premium of every choice on
every smaller menu that keeps all choices at the decision of the choice.
The construction premium of a choice on a smaller menu stays close to
its construction premium on the full menu. Across choices and smaller
menus, the construction premium on a smaller menu correlates 0.97 with
the construction premium on the full menu.

\begin{CSLReferences}{1}{1}
\bibitem[\citeproctext]{ref-abdi2017}
Abdi, Farshid, and Angelo Ranaldo. 2017. {``A Simple Estimation of
Bid-Ask Spreads from Daily Close, High, and Low Prices.''} \emph{Review
of Financial Studies} 30 (12): 4437--80.
\url{https://doi.org/10.1093/rfs/hhx084}.

\bibitem[\citeproctext]{ref-asness2013}
Asness, Clifford S., and Andrea Frazzini. 2013. {``The Devil in {HML}'s
Details.''} \emph{Journal of Portfolio Management} 39 (4): 49--68.
\url{https://doi.org/10.3905/jpm.2013.39.4.049}.

\bibitem[\citeproctext]{ref-asparouhova2010}
Asparouhova, Elena, Hendrik Bessembinder, and Ivalina Kalcheva. 2010.
{``Liquidity Biases in Asset Pricing Tests.''} \emph{Journal of
Financial Economics} 96 (2): 215--37.
\url{https://doi.org/10.1016/j.jfineco.2009.12.011}.

\bibitem[\citeproctext]{ref-asparouhova2013}
Asparouhova, Elena, Hendrik Bessembinder, and Ivalina Kalcheva. 2013.
{``Noisy Prices and Inference Regarding Returns.''} \emph{Journal of
Finance} 68 (2): 665--714. \url{https://doi.org/10.1111/jofi.12010}.

\bibitem[\citeproctext]{ref-avramov2023}
Avramov, Doron, Si Cheng, Lior Metzker, and Stefan Voigt. 2023.
{``Integrating Factor Models.''} \emph{Journal of Finance} 78 (3):
1593--646. \url{https://doi.org/10.1111/jofi.13226}.

\bibitem[\citeproctext]{ref-berk1999}
Berk, Jonathan B., Richard C. Green, and Vasant Naik. 1999. {``Optimal
Investment, Growth Options, and Security Returns.''} \emph{Journal of
Finance} 54 (5): 1553--607.
\url{https://doi.org/10.1111/0022-1082.00161}.

\bibitem[\citeproctext]{ref-bryzgalova2023}
Bryzgalova, Svetlana, Jiantao Huang, and Christian Julliard. 2023.
{``Bayesian Solutions for the Factor Zoo: We Just Ran Two Quadrillion
Models.''} \emph{Journal of Finance} 78 (1): 487--557.
\url{https://doi.org/10.1111/jofi.13197}.

\bibitem[\citeproctext]{ref-cattaneo2024}
Cattaneo, Matias D., Richard K. Crump, Max H. Farrell, and Yingjie Feng.
2024. {``On Binscatter.''} \emph{American Economic Review} 114 (5):
1488--514. \url{https://doi.org/10.1257/aer.20221576}.

\bibitem[\citeproctext]{ref-cattaneo2020}
Cattaneo, Matias D., Richard K. Crump, Max H. Farrell, and Ernst
Schaumburg. 2020. {``Characteristic-Sorted Portfolios: Estimation and
Inference.''} \emph{The Review of Economics and Statistics} 102 (3):
531--51. \url{https://doi.org/10.1162/rest_a_00883}.

\bibitem[\citeproctext]{ref-crsp2026}
Center for Research in Security Prices. 2026. \emph{{CRSP} Monthly Stock
File ({CIZ}), {CRSP} Daily Stock File ({CIZ}), and {CRSP/Compustat}
Merged Database}. Wharton Research Data Services, accessed October 2026.
\url{https://wrds-www.wharton.upenn.edu/pages/about/data-vendors/center-for-research-in-security-prices-crsp/}.

\bibitem[\citeproctext]{ref-chen2023}
Chen, Andrew Y., and Mihail Velikov. 2023. {``Zeroing in on the Expected
Returns of Anomalies.''} \emph{Journal of Financial and Quantitative
Analysis} 58 (3): 968--1004.
\url{https://doi.org/10.1017/s0022109022000874}.

\bibitem[\citeproctext]{ref-chen2020}
Chen, Andrew Y., and Tom Zimmermann. 2020. {``Publication Bias and the
Cross-Section of Stock Returns.''} \emph{The Review of Asset Pricing
Studies} 10 (2): 249--89. \url{https://doi.org/10.1093/rapstu/raz011}.

\bibitem[\citeproctext]{ref-chen2022}
Chen, Andrew Y., and Tom Zimmermann. 2022. {``Open Source
Cross-Sectional Asset Pricing.''} \emph{Critical Finance Review} 11 (2):
207--64. \url{https://doi.org/10.1561/104.00000112}.

\bibitem[\citeproctext]{ref-chung2014}
Chung, Kee H., and Hao Zhang. 2014. {``A Simple Approximation of
Intraday Spreads Using Daily Data.''} \emph{Journal of Financial
Markets} 17: 94--120.
\url{https://doi.org/10.1016/j.finmar.2013.02.004}.

\bibitem[\citeproctext]{ref-coqueret2025}
Coqueret, Guillaume, and Christophe Pérignon. 2025. {``Persistent
Anomalies and Nonstandard Errors.''} HEC Paris Research Paper 1578.

\bibitem[\citeproctext]{ref-debondt1985}
De Bondt, Werner F. M., and Richard Thaler. 1985. {``Does the Stock
Market Overreact?''} \emph{The Journal of Finance} 40 (3): 793--805.
\url{https://doi.org/10.1111/j.1540-6261.1985.tb05004.x}.

\bibitem[\citeproctext]{ref-famafrench1993}
Fama, Eugene F., and Kenneth R. French. 1993. {``Common Risk Factors in
the Returns on Stocks and Bonds.''} \emph{Journal of Financial
Economics} 33 (1): 3--56.
\url{https://doi.org/10.1016/0304-405X(93)90023-5}.

\bibitem[\citeproctext]{ref-famafrench2015}
Fama, Eugene F., and Kenneth R. French. 2015. {``A Five-Factor Asset
Pricing Model.''} \emph{Journal of Financial Economics} 116 (1): 1--22.
\url{https://doi.org/10.1016/j.jfineco.2014.10.010}.

\bibitem[\citeproctext]{ref-frazzini2012}
Frazzini, Andrea, Ronen Israel, and Tobias J. Moskowitz. 2012.
{``Trading Costs of Asset Pricing Anomalies.''} Working paper, Chicago
Booth Paper No. 14-05.

\bibitem[\citeproctext]{ref-frazzini2018}
Frazzini, Andrea, Ronen Israel, and Tobias J. Moskowitz. 2018.
{``Trading Costs.''} Working paper.

\bibitem[\citeproctext]{ref-frazzini2014}
Frazzini, Andrea, and Lasse Heje Pedersen. 2014. {``Betting Against
Beta.''} \emph{Journal of Financial Economics} 111 (1): 1--25.
\url{https://doi.org/10.1016/j.jfineco.2013.10.005}.

\bibitem[\citeproctext]{ref-french2026}
French, Kenneth R. 2026. \emph{{Fama/French} 3 Factors and {Fama/French}
5 Factors (2x3)}. Kenneth R. French Data Library, accessed October 2026.
\url{https://mba.tuck.dartmouth.edu/pages/faculty/ken.french/data_library.html}.

\bibitem[\citeproctext]{ref-frey2026a}
Frey, Christoph, Christoph Scheuch, Stefan Voigt, and Patrick Weiss.
2026a. {``Premia, Trading Costs, and Construction Choices: The {Tidy
Finance} Factor Library.''} Working paper.

\bibitem[\citeproctext]{ref-frey2026b}
Frey, Christoph, Christoph Scheuch, Stefan Voigt, and Patrick Weiss.
2026b. {``{tidyfinance}: Transparent Factor Construction for Empirical
Asset Pricing.''} Working paper.

\bibitem[\citeproctext]{ref-goudarzi2026}
Goudarzi, Arman, and Matthew C. Ringgenberg. 2026. {``Specification
Choices in Asset Pricing.''} Working paper.

\bibitem[\citeproctext]{ref-gruber2026}
Gruber, Luis, Gregor Kastner, Stefan Voigt, and Patrick Weiss. 2026.
{``Uncertainty Everywhere: Integrating Conceptual Uncertainty in the
Stochastic Discount Factor.''} LTI Working Paper.

\bibitem[\citeproctext]{ref-harvey2016}
Harvey, Campbell R., Yan Liu, and Heqing Zhu. 2016. {``{\ldots{}} and
the Cross-Section of Expected Returns.''} \emph{Review of Financial
Studies} 29 (1): 5--68. \url{https://doi.org/10.1093/rfs/hhv059}.

\bibitem[\citeproctext]{ref-hasler2023}
Hasler, Mathias. 2023. {``Looking Under the Hood of Data-Mining.''} SSRN
Working Paper 4279944.
\url{https://papers.ssrn.com/sol3/papers.cfm?abstract_id=4279944}.

\bibitem[\citeproctext]{ref-hasler2025}
Hasler, Mathias. 2025. {``Is the Value Premium Smaller Than We
Thought?''} \emph{Critical Finance Review} 14 (3): 357--86.
\url{https://doi.org/10.1561/104.00000161}.

\bibitem[\citeproctext]{ref-hou2020}
Hou, Kewei, Chen Xue, and Lu Zhang. 2020. {``Replicating Anomalies.''}
\emph{Review of Financial Studies} 33 (5): 2019--133.
\url{https://doi.org/10.1093/rfs/hhy131}.

\bibitem[\citeproctext]{ref-jensen2026}
Jensen, Theis Ingerslev, Bryan T. Kelly, Semyon Malamud, and Lasse Heje
Pedersen. 2026. {``Machine Learning and the Implementable Efficient
Frontier.''} \emph{Review of Financial Studies} 39 (10): 3035--78.
\url{https://doi.org/10.1093/rfs/hhag022}.

\bibitem[\citeproctext]{ref-jensen2023}
Jensen, Theis Ingerslev, Bryan T. Kelly, and Lasse Heje Pedersen. 2023.
{``Is There a Replication Crisis in Finance?''} \emph{Journal of
Finance} 78 (5): 2465--518. \url{https://doi.org/10.1111/jofi.13249}.

\bibitem[\citeproctext]{ref-kelly2019}
Kelly, Bryan T., Seth Pruitt, and Yinan Su. 2019. {``Characteristics Are
Covariances: A Unified Model of Risk and Return.''} \emph{Journal of
Financial Economics} 134 (3): 501--24.
\url{https://doi.org/10.1016/j.jfineco.2019.05.001}.

\bibitem[\citeproctext]{ref-kozak2018}
Kozak, Serhiy, Stefan Nagel, and Shrihari Santosh. 2018. {``Interpreting
Factor Models.''} \emph{Journal of Finance} 73 (3): 1183--223.
\url{https://doi.org/10.1111/jofi.12612}.

\bibitem[\citeproctext]{ref-menkveld2024}
{Menkveld, Albert J., Anna Dreber, Felix Holzmeister, et al.} 2024.
{``Nonstandard Errors.''} \emph{Journal of Finance} 79 (3): 2339--90.
\url{https://doi.org/10.1111/jofi.13337}.

\bibitem[\citeproctext]{ref-newey1987}
Newey, Whitney K., and Kenneth D. West. 1987. {``A Simple, Positive
Semi-Definite, Heteroskedasticity and Autocorrelation Consistent
Covariance Matrix.''} \emph{Econometrica} 55 (3): 703--8.
\url{https://doi.org/10.2307/1913610}.

\bibitem[\citeproctext]{ref-novymarx2016}
Novy-Marx, Robert, and Mihail Velikov. 2016. {``A Taxonomy of Anomalies
and Their Trading Costs.''} \emph{Review of Financial Studies} 29 (1):
104--47. \url{https://doi.org/10.1093/rfs/hhv063}.

\bibitem[\citeproctext]{ref-patton2020}
Patton, Andrew J., and Brian M. Weller. 2020. {``What You See Is Not
What You Get: The Costs of Trading Market Anomalies.''} \emph{Journal of
Financial Economics} 137: 515--49.
\url{https://doi.org/10.1016/j.jfineco.2020.02.012}.

\bibitem[\citeproctext]{ref-soebhag2024}
Soebhag, Amar, Bart Van Vliet, and Patrick Verwijmeren. 2024.
{``Non-Standard Errors in Asset Pricing: Mind Your Sorts.''}
\emph{Journal of Empirical Finance} 78: 101517.
\url{https://doi.org/10.1016/j.jempfin.2024.101517}.

\bibitem[\citeproctext]{ref-walter2024}
Walter, Dominik, Rüdiger Weber, and Patrick Weiss. 2024.
{``Methodological Uncertainty in Portfolio Sorts.''} Working paper.

\bibitem[\citeproctext]{ref-zhang2005}
Zhang, Lu. 2005. {``The Value Premium.''} \emph{Journal of Finance} 60
(1): 67--103. \url{https://doi.org/10.1111/j.1540-6261.2005.00725.x}.

\end{CSLReferences}
\end{document}